\documentclass[11pt,a4paper]{article}

\usepackage[a4paper,margin=2.6cm]{geometry}
\usepackage{amsmath,amssymb,mathtools,bm}
\usepackage{physics}
\usepackage{tikz}
\usetikzlibrary{quantikz2}
\usepackage{booktabs}
\usepackage{paralist}
\usepackage{enumitem}
\usepackage{microtype}
\usepackage[nolist]{acronym}
\usepackage[hidelinks]{hyperref}
\usepackage[numbers,sort&compress]{natbib} 
\usepackage{xcolor}
\usepackage{todonotes}
\usepackage{hyphenat}
\usepackage{subcaption}
\usepackage{graphicx}
\usepackage{placeins}
\usepackage{cleveref}
\usepackage{utfsym}
\usepackage{authblk}
\crefname{section}{section}{sections}
\Crefname{section}{Section}{Sections}
\crefname{equation}{eq.}{eqs.}
\Crefname{equation}{Equation}{Equations}
\crefname{figure}{figure}{figures}
\crefname{appendix}{appendix}{appendices} 
\Crefname{appendix}{Appendix}{Appendices}

\newcommand{\Hzz}{H_{ZZ}}
\newcommand{\UR}[1]{\mathrm{UR}(#1)}
\newcommand{\Hc}{H_c}

\newcommand{\Uc}{U_c}
\newcommand{\UI}{U_I}
\newcommand{\Tord}{\mathcal T}

\DeclarePairedDelimiterX\opbra[1]{\langle}{\vert}{\mskip-3mu\delimsize\langle\kern0.15ex\mathopen{}#1}
\DeclarePairedDelimiterX\opket[1]{\vert}{\rangle}{#1\kern0.15ex\delimsize\rangle\mskip-3mu}
\DeclarePairedDelimiterX\opbraket[2]{\langle}{\rangle}{\mskip-3mu\delimsize\langle\kern0.15ex\mathopen{}#1\kern0.15ex\delimsize\vert\kern0.15ex\mathopen{}#2\kern0.15ex\delimsize\rangle\mskip-3mu}
\DeclarePairedDelimiterX\opketbra[2]{\vert}{\vert}{#1\kern0.15ex\delimsize\rangle\mskip-3mu\delimsize\rangle\delimsize\langle\mskip-3mu\delimsize\langle\kern0.15ex\mathopen{}#2}
\DeclarePairedDelimiterX\opsandwich[3]{\langle}{\rangle}{\mskip-3mu\delimsize\langle\kern0.15ex\mathopen{}#1\,\delimsize\vert\kern0.15ex\mathopen{}#2\kern0.15ex\delimsize\vert\kern0.15ex\mathopen{}#3\kern0.15ex\delimsize\rangle\mskip-3mu}
\renewcommand{\i}{\ensuremath{\mathrm{i}}} 
\newcommand{\e}{\ensuremath{\mathrm{e}}} 

\usepackage{dsfont}   
\usepackage{etoolbox} 

\renewcommand{\Re}{\operatorname{Re}} 
\renewcommand{\Im}{\operatorname{Im}} 
\DeclareMathOperator{\conv}{conv} 
\DeclareMathOperator{\dist}{dist} 
\DeclareMathOperator{\spec}{spec} 

\newcommand{\CC}{\mathbb{C}}

\newcommand{\1}{\mathds{1}} 

\newcommand{\argdot}{{\,\cdot\,}} 
\renewcommand{\vec}[1]{\mathbf{#1}} 

\DeclareMathOperator{\LandauO}{\mathrm{O}}

\newcommand{\fro}{\mathrm{F}} 
\DeclarePairedDelimiterXPP\snorm[1]{}\lVert\rVert{_\infty}{\ifblank{#1}{\,\cdot\,}{#1}}   
\DeclarePairedDelimiterXPP\fnorm[1]{}\lVert\rVert{_{\fro}}{\ifblank{#1}{\,\cdot\,}{#1}}   
\DeclarePairedDelimiterXPP\dnorm[1]{}\lVert\rVert{_\diamond}{\ifblank{#1}{\,\cdot\,}{#1}}   

\undef\abs \undef\norm \undef\bra \undef\ket \undef\braket \undef\ketbra
\DeclarePairedDelimiterX\norm[1]\lVert\rVert{\ifblank{#1}{\,\cdot\,}{#1}}   
\DeclarePairedDelimiterX{\abs}[1]{\lvert}{\rvert}{\ifblank{#1}{\,\cdot\,}{#1}}
\DeclarePairedDelimiter{\bra}{\langle}{\vert}
\DeclarePairedDelimiter{\ket}{\vert}{\rangle}

\DeclarePairedDelimiterX\braket[2]{\langle}{\rangle}{#1\kern0.15ex\delimsize\vert\kern0.15ex\mathopen{}#2}
\DeclarePairedDelimiterX\ketbra[2]{\vert}{\vert}{#1\kern0.15ex\delimsize\rangle\delimsize\langle\kern0.15ex\mathopen{}#2}

\DeclarePairedDelimiterX\Set[1]\{\}{#1}
\DeclarePairedDelimiterX\innerp[2]{\langle}{\rangle}{\ifblank{#1}{\,\cdot\,}{#1} , \ifblank{#2}{\,\cdot\,}{#2}}

\newcommand{\framedplot}[2][\linewidth]{{%
  \setlength{\fboxsep}{3pt}\setlength{\fboxrule}{0.4pt}%
  \fbox{\includegraphics[width=\dimexpr#1-2\fboxsep-2\fboxrule\relax]{#2}}}}

\definecolor{martin}{rgb}{0,.4,1}

\definecolor{niklas}{rgb}{0.5,0,0.5}

\definecolor{michael}{rgb}{0,0.35,0}

\definecolor{markus}{rgb}{0,0.85,0}

\definecolor{patrick}{rgb}{0,0,0.5}

\definecolor{alejandro}{rgb}{0.6,0.4,0}

\definecolor{mo_color}{rgb}{1,0.39,0.39}

\definecolor{dco_color}{rgb}{0.757, 0.133, 0.404}

\definecolor{claudecolor}{rgb}{0.72,0.35,0.02}

\definecolor{fablecolor}{rgb}{0.0,0.45,0.55}

\definecolor{opuscolor}{rgb}{0.45,0.25,0.8}

\title{Identifying and correcting finite-pulse-time errors in trapped-ion entangling gates via SPELL}
\author[1]{Daniel Cohen}

\author[1]{Michael Fromm}

\author[1]{Theeraphot Sriarunothai}

\author[1]{Koray Dinçer}

\author[2]{Niklas Rohling}

\author[1]{Christian Piltz}

\author[2]{Martin Kliesch}

\author[1]{Michael Johanning}

\affil[1]{eleQtron GmbH, Heeserstr.\ 5, 57072 Siegen, Germany}
\affil[2]{Hamburg University of Technology, Institute for Quantum Inspired and Quantum Optimization, 21079 Hamburg, Germany}
\date{}

\begin{document}
\maketitle
\hypersetup{
    pdftitle = {Identifying and correcting finite-pulse-time errors in trapped-ion entangling gates via SPELL},
    pdfsubject = {Quantum physics: dynamical decoupling; finite pulse-width errors; and gate characterization},
    pdfkeywords = {dynamical decoupling; DD; universally robust sequences; UR; average Hamiltonian theory; AHT; finite; pulse; width; time; errors; trapped ions; MAGIC; gate set tomography; GST; robust phase estimation; Hadamard decoupling; SPELL; RPE}
}

\begin{abstract}
Progress in quantum computing requires understanding the mechanisms that limit gate performance, devising schemes to suppress them, and validating them experimentally.
Here, we demonstrate a diagnosis--repair--validation cycle for an entangling gate in a microwave-driven trapped-ion register with a static magnetic-field gradient. Compressive gate-set tomography (GST) reveals an unwanted qubit-qubit interaction and an incorrect entangling gate angle, both caused by the finite duration of dynamical-decoupling pulses, which are required to enter the high-fidelity regime. These pulses modify the effective interaction, making a single maximally entangling gate-time calibration insufficient for all input product states. We suppress the unwanted interaction while preserving the intended coupling by interleaving decoupling blocks with Hadamard sign patterns, a scheme we call the sign-patterned exchange-eliminating layer (SPELL).
Implemented as virtual Z gates through drive-phase changes, this correction requires no additional pulses or gate time.
GST on two qubits and robust phase estimation on up to four qubits confirm suppression to the noise floor and restoration of the target angle through the predicted timing correction, in quantitative agreement with a parameter-free model. These results establish finite pulse duration as a predictable and correctable error source in interaction-preserving dynamical decoupling entangling gates.
\end{abstract}

\section{Introduction}
\Acp{QPU} hold the promise of enhancing computational
capability~\cite{manin1980,benioff1980,feynman1982,shor1997,lloyd1996}. 
Scaling a \ac{QPU} requires progress on two fronts at once: a robust and versatile control that
is able to perform a universal set of gates with accuracy beyond a certain threshold \cite{Aharonov2008}, and characterization
and calibration methods that validate its performance and reveal the remaining errors and, ideally, their nature so that they can be further suppressed. 
\begin{figure*}
	\centering
	\includegraphics[width=0.4\linewidth]{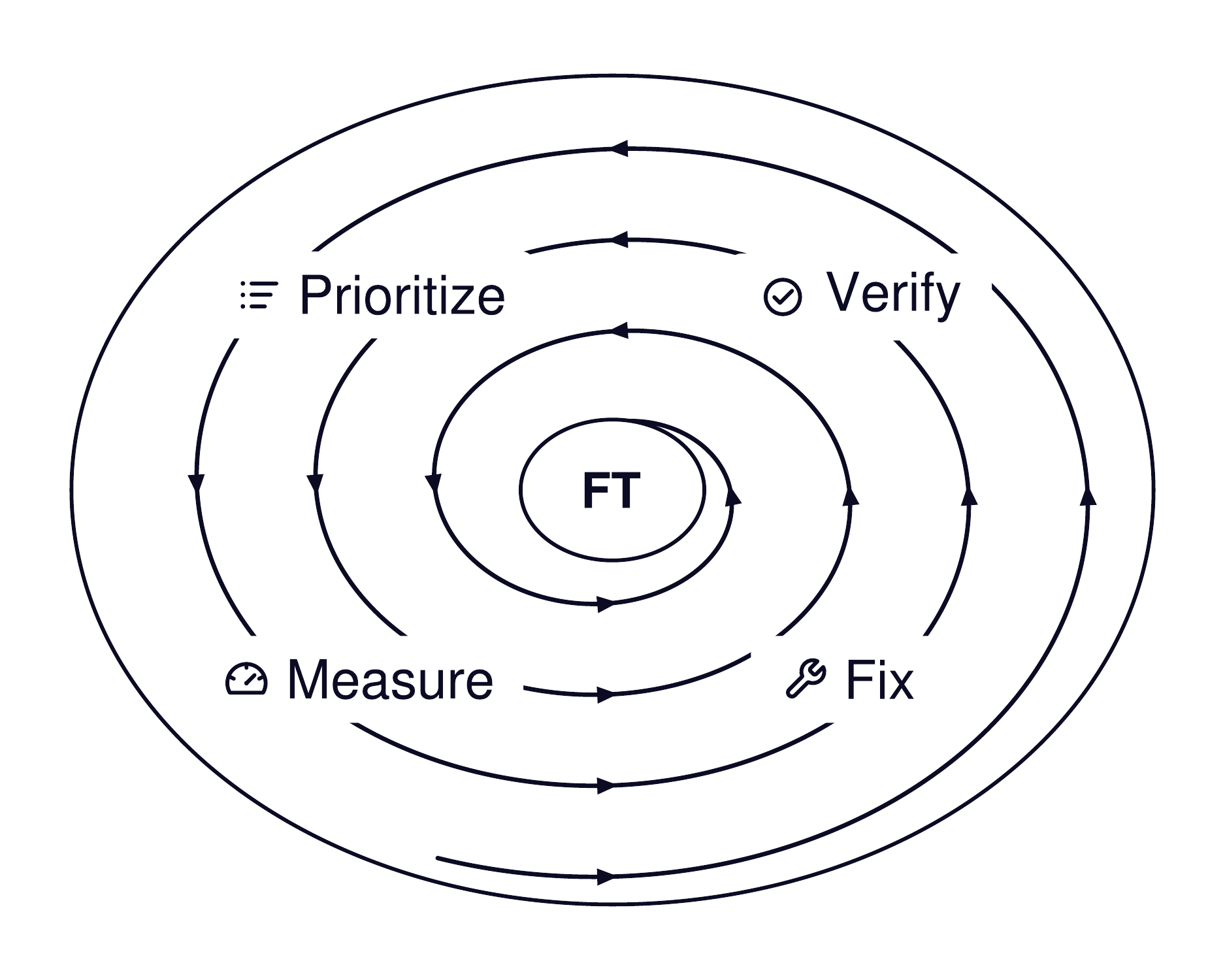}
	\caption{The ``Smolin spiral'' (engineering cycle): errors are iteratively prioritized, measured, fixed, and verified until they reach a ``sub-threshold'' regime, where fault-tolerant quantum information processing becomes possible. 
    Adapted from Flammia's QIP tutorial~\cite{flammia2017qip}. 
    }
	\label{fig:SmolinSpiral}
\end{figure*}
Owing to their robustness against \ac{SPAM} errors, the most widely used characterization methods are \ac{RB} 
\cite{emerson2005,knill2008,magesan2011,magesan2012pra,wallman2018,helsen2022,heinrich2022} and \ac{GST}~\cite{blumekohout2013,blumekohout2017,nielsen2021}. 
Also state and process tomography provide insight into the operator content of the implementation but are sensitive to \ac{SPAM} errors~\cite{merkel2013,chow2009}.
\Ac{RB} is comparatively fast but provides little information about the system, as it returns a proxy \cite{proctor2017} for the average error rate per Clifford gate~\cite{knill2008,magesan2011}.
Even in the interleaved variant, the
error rate of an individual gate is still only one figure of merit
characterizing that gate's performance~\cite{magesan2012,carignandugas2019}, 
and the estimate can suffer from large systematic uncertainties~\cite{epstein2014,proctor2017}. 
\Ac{GST}, on the other hand, is measurement-intensive but yields comprehensive tomographic information:
it estimates the entire gate set self-consistently, with no reference frame
assumed a priori and no trusted operations
required~\cite{blumekohout2017,nielsen2021}.
Therefore, it is a natural framework in which to assess gate performance, and it has exposed coherent and correlated errors in multi-qubit processors~\cite{rudinger2021,sarovar2020}. 
Its cost, however, grows steeply
with register size in both sequence count and number of estimated parameters.
mGST \cite{brieger2023} reduces that cost by exploiting the fact that physical gates typically can be approximated with a low Kraus rank, and thus reconstructs the gate set from fewer sequences than required by full \ac{GST}.

The \ac{GST} reconstruction returns each implemented gate as a \ac{PTM}, providing diagnostic information \cite{blumekohout2022taxonomy}. 
By restricting the reconstruction to Kraus rank one, mGST \cite{brieger2023,brieger2024thesis} can estimate a unitary approximation to each gate, which ideally coincides with the target gate. Deviations can then typically be reduced through recalibration. Higher-rank reconstructions also capture incoherent errors, reflected in the non-leading eigenvalues of the Choi matrices. Together, these capabilities support a cycle of experimental characterization, error modelling, suppression-strategy development, and verification (\cref{fig:SmolinSpiral}).

Microwave-driven trapped ions in a static magnetic field gradient offer a promising route for a scalable \ac{QPU}~\cite{lekitsch2017}. The gradient renders the qubit transition
frequency position dependent, so individual ions are addressed spectrally by
long-wavelength radiation.
Thus, removing
the engineering overhead that dominates the effort in laser-driven quantum gates
~\cite{mintert2001,johanning2009,piltz2016,weidt2016}. The same
gradient that provides addressability also couples the ions'
magnetic-field-sensitive states to the motional modes of the ion chain via the
\ac{MAGIC}~\cite{mintert2001,johanning2009,wolk2017}. This interaction mediates an
effective, always-on spin--spin interaction of the form
\begin{equation}
  H_{ZZ} = \frac{1}{2}\sum_{i=1}^{N_\mathrm{ions}}\sum_{j<i} J_{ij}Z_iZ_j ,
  \label{eq:HZZ}
\end{equation}
where $Z_i$ is the Pauli matrix of the $i$-th ion in the $z$ direction, $N_\mathrm{ions}$ is the number of ions in the register and
$J_{ij}$ is the effective coupling between the two ions $i$ and $j$. The
validity of this description and the corrections beyond it have been analyzed
in this setting~\cite{wolk2017,nagies2025}. 
Throughout this work we take $H_{ZZ}$ as the effective qubit-qubit Hamiltonian that we want to calibrate. 

Although, in principle, the spin--spin interaction can induce an entangling
\ac{CZ} gate up to single-qubit rotations, the coupling strengths
$J_{ij}$ attainable with a static gradient are considerably weaker than the decay rates associated with the qubits' bare coherence time, sometimes by two orders of magnitude~\cite{mintert2001,weidt2016,Nunnerich2025,Piltz2013}. 
Therefore, the registers dephase long
before the conditional $\pi/2$-phase has accumulated.

\Ac{DD} is the well-established method of choice for
prolonging quantum register coherence times. It began with the seminal spin
echo~\cite{hahn1950}, in which a single refocusing pulse reverses the phase
accumulated under a static magnetic field inhomogeneity. Its modern form descends from
coherent averaging in \ac{NMR}~\cite{haeberlen1968} through the bang-bang and
bounded-control formulations of open-system
decoupling~\cite{viola1999,viola2003,wocjan2006}, in which the free-evolution
intervals themselves are optimized against the bath spectrum to suppress
dephasing~\cite{uhrig2007}. These
constructions treat the pulses as instantaneous and exact. Because real pulses
are neither, subsequent developments have made the individual rotations
self-correcting: composite pulses that cancel amplitude (pulse-area) and
detuning errors to a chosen order~\cite{wimperis1994,cummins2003,brown2004},
transplanted into \ac{DD} sequences as robust refocusing
elements~\cite{souza2011,alvarez2012,genov2014, barthel2023}, and \ac{UR}
sequences of arbitrary order~\cite{genov2017} that now make it possible to hold
a single qubit coherent far beyond its bare dephasing time, on this platform
and others~\cite{piltz2016}.

Finite-duration effects are recognized as a limitation of \ac{DD} generally~\cite{pasini2009,khodjasteh2005} and of pulsed sensing protocols in particular~\cite{ishikawa2018}.
Our decoupling task is an instance of selective recoupling:
the sequence must retain the $Z_iZ_j$ interaction while it suppresses dephasing.
In \ac{NMR}, selective recoupling is established for instantaneous pulses~\cite{jones1999,leung2000,leung2002,stollsteimer2001}.
In trapped ions, pulsed \ac{DD} schemes building robust entangling gates from the sequence itself have been proposed~\cite{arrazola2018,dong2021}, and laser-free entangling gates with intrinsic \ac{DD} have been demonstrated~\cite{srinivas2021}.
To the best of our knowledge, the consequences of finite pulse time for such an interaction-preserving sequence have not been analyzed.

In this work, we show that applying the \ac{DD} sequence during the entangling operation causes a structured error. 
Though, in principle, a $\pi$-pulse acting on both ions conserves the $Z_iZ_j$ interaction, the finite duration of the pulse changes the effective $Z_iZ_j$ interaction for the duration of the pulse. 
The resulting interaction after the \ac{DD} sequence consists of different (parasitic) transverse two-body terms.
As a practical consequence, the entangling operation becomes \emph{state dependent}: the parasitic terms make the accumulated conditional phase differ between input states.
Therefore, no single calibration of the gate duration serves all inputs. 

We further show that these residual terms can be removed or suppressed by an additional Hadamard decoupling layer, e.g.\ successive \ac{UR}
blocks conjugated by local $Z$ rotations drawn from a Hadamard sign matrix,
which conserve the form of $H_{ZZ}$ while reversing the sign of the parasitic terms. We call the resulting decoupling scheme \emph{\ac{SPELL}}. 

The sign-matrix construction is the same device that implements selective
recoupling in \ac{NMR}~\cite{jones1999,leung2000,leung2002}, albeit in a rotated basis that permits an error-free virtual implementation.
We use that freedom in the direction of keeping $Z_iZ_j$
while removing the finite pulse errors. This layer is essentially
free, since the required $Z$ rotations are realized virtually, as $\pi$ phase
shifts of the drive, so they take no time and introduce no additional pulse-area error.

We demonstrate the complete characterization--repair--validation cycle experimentally
on a microwave-driven trapped-ion register using compressive \ac{GST}.

The reconstructions reveal coherent errors in the entangling gate which we identify as finite-pulse errors.
Then we validate their suppression through a gate-time correction and
the \ac{SPELL} decoupling scheme. As a practical application, we show that \ac{SPELL} reduces leakage
from the selected subspace in \ac{RPE} experiments on two- and four-ion registers. 

In its structure, the paper hence follows the measurement--model--correction--validation cycle of \cref{fig:SmolinSpiral}.
\Cref{sec:methods} introduces the microwave-driven register and the characterization tool used throughout, compressive \ac{GST} (mGST), together with the error measures in which all results are reported.
\Cref{sec:experiment} is the measurement: mGST is applied to the \ac{UR}-decoupled two-qubit gate, where it reveals a conditional phase well short of the maximally entangling value.
\Cref{sec:theory} derives the model that accounts for this observation, the effective Hamiltonian of a \ac{MAGIC} register driven by pulses of finite duration, and shows that it predicts both an elongation of the gate time and parasitic transverse two-qubit terms.
\Cref{sec:hadamard} develops \ac{SPELL}, the virtual-$Z$ sign-matrix layer that removes the transverse terms at no cost in time or pulse-area error.
\Cref{sec:validation_mgst} validates the correction tomographically, while \cref{sec:validation_rpe} demonstrates its application to
\ac{RPE} on two- and four-ion registers.
\Cref{sec:conclusion} summarizes the results and outlines future directions.

\section{Platform and characterization toolbox} \label{sec:methods}
This section establishes the measurement protocols and the figures of merit we use. 
We describe the register, review compressive \ac{GST}, and define the error measures reported in our \ac{GST} reconstructions. 
Readers familiar with these tools can proceed directly to \cref{sec:experiment}.

\subsection{Microwave-driven ion register} \label{subsec:platform}
\begin{figure}[!tbp]
	\centering
	\includegraphics[width=0.40\linewidth]{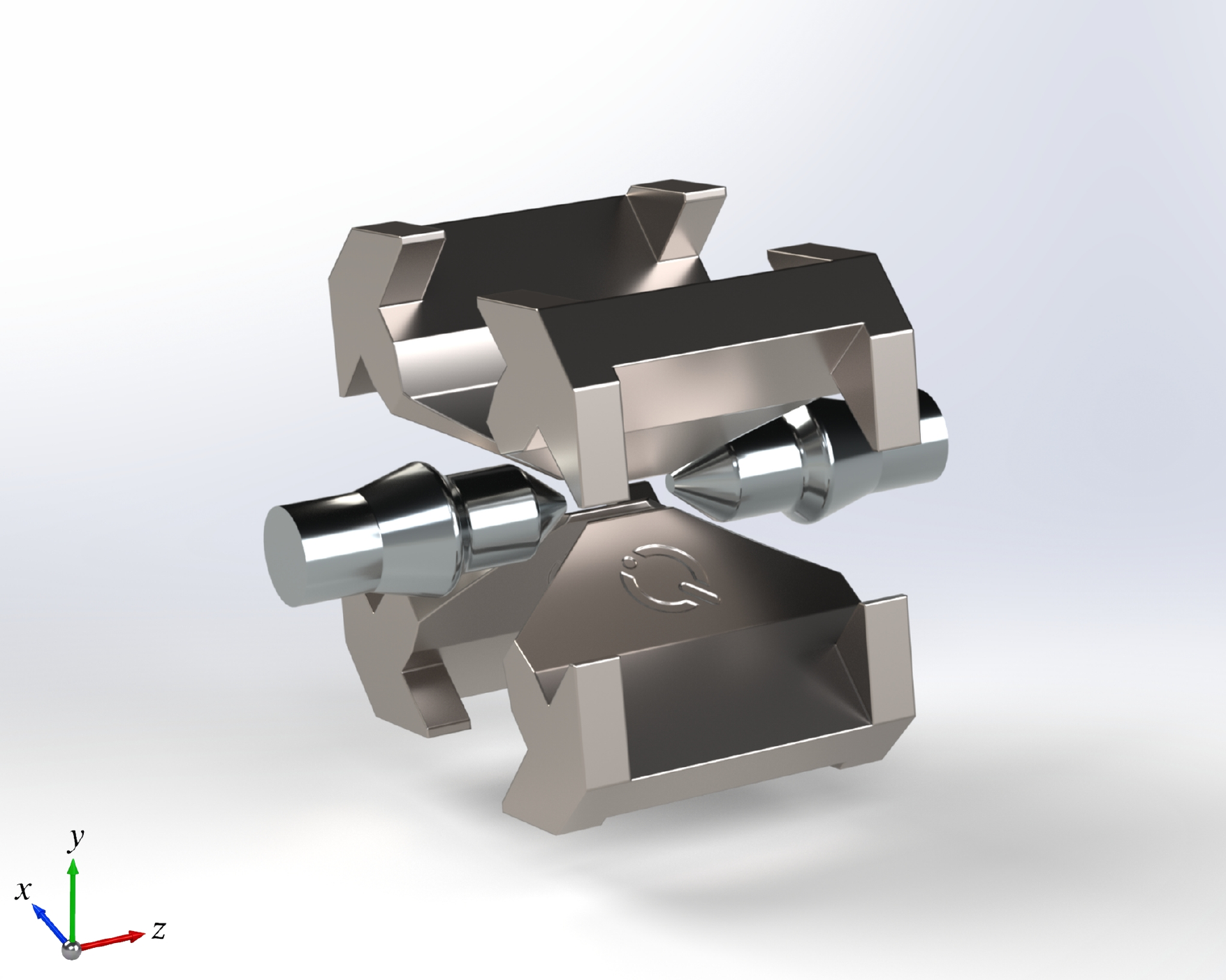}
	\caption{Illustrative rendering of the Paul-trap quantum processing unit developed by eleQtron GmbH, serving as the experimental platform for this work. The unit is designed to operate with $^{171}\mathrm{Yb}^{+}$ ions and employs a linear magnetic-field gradient along the $z$-axis to enable microwave-driven quantum control and effective spin-spin interactions through the \ac{MAGIC} scheme.}
	\label{fig:eQ_ruby_trap}
\end{figure}

The experiments are performed on eleQtron's \texttt{Ruby}-type
  trapped-ion processor\footnote{\url{https://eleqtron.com/product/}} (with illustration in \cref{fig:eQ_ruby_trap})
  operating on the hyperfine
  ground states of $^{171}\mathrm{Yb}^+$, in a static magnetic-field gradient of
  $\Delta B = 14.4\,\mathrm{T/m}$ that both renders the qubits spectrally
  addressable~\cite{Piltz2014} and generates the \ac{MAGIC} spin--spin coupling~\cite{Khromova2011}. The axial secular
  frequency is $\nu_z = 2\pi \times 124.7$~kHz and the global microwave drive
  has a Rabi frequency $\Omega \approx 2\pi \times 24.9$~kHz.  Two
  qubit manifolds are used to encode information:
  \begin{itemize}
    \item \textbf{$\sigma$-qubit}: The magnetic-field-sensitive transition between the states $\ket{S_{1/2}, F=0}$ and $\ket{S_{1/2}, F=1, m_F=+1}$, used mostly in the context of this work.
    \item \textbf{$\pi$-qubit}: The first-order-insensitive clock transition between the states $\ket{S_{1/2}, F=0}$ and $\ket{S_{1/2}, F=1, m_F=0}$, used for single-qubit benchmarking of mGST, see \cref{app:1Q}.
\end{itemize}
Here $S_{1/2}$ denotes the electronic ground state with orbital angular momentum quantum number $L=0$ and total electronic angular momentum quantum number $J=1/2$. $(F, m_F)$ are the quantum numbers of the ion's total angular momentum, $\mathbf{F}=\mathbf{I}+\mathbf{J}$, with $\mathbf{I}$ the nuclear spin.
The bare dephasing time on the $\sigma$ transition is
  $T_2 <\,1 \text{ms}$, which is much shorter than
  $\pi/(2J)$, the time needed to accumulate a conditional $\pi/2$ phase. Therefore, the
  entangling gate is run inside a \ac{UR} decoupling sequence~\cite{genov2017} throughout this work.  
We henceforth refer to this gate as the \ac{UR}-decoupled two-qubit gate. More specifically, in the experimental implementation we have used 14 repeated applications of the $\UR{8}$ sequence.

\subsection{Tomographic characterization with mGST}
\label{subsec:mGST_overview}
For completeness, we review \acf{GST} \cite{blumekohout2017,nielsen2021}, which estimates a description of a quantum experiment from measurement data in a self-consistent manner. It does not require highly calibrated components, as in conventional quantum tomography, and is inherently compatible with \ac{SPAM} errors, which are reported as part of the whole procedure. 

Ideally, we would like to have a quantum device preparing the pure initial state
$\rho = \ketbra{0}{0}^{\otimes n}$, 
allowing us to perform unitary gates $(G_i)_i$ acting as $\mathcal G_i(X) = G_iX G_i^\dagger$ on an input operator $X$, and performing a computational basis measurement given by the \ac{POVM} element $E_j = \ketbra{j}{j}$. 
Due to noise and control imperfections, a real quantum device does not implement these operations exactly. 
Our goal is to estimate a description of the implementation by running gate sequences and measuring repeatedly. 
To this end, we restrict our model to time-stationary, context-independent errors: 
We model the quantum device by the triplet $\mathcal{X}=\big((E_j)_j,(\mathcal G_i)_i,\rho\big)$, where 
\begin{itemize}
\item the device is always prepared in the same initial state $\rho$, 
\item based on classical input instructions the device performs operations from the family of \ac{CPT} maps $(\mathcal G_i)_i$, 
\item it finally performs a measurement given by the \ac{POVM} $(E_j)_j$. 
\end{itemize}
Then, after executing the gate sequence $\vec i \equiv i_1,\dots,i_\ell$ we obtain a measurement outcome $j$ with the Born probability
\begin{equation}\label{eq:BornProb}
    p_{j|\vec i}=\Tr\!\big[E_j\,\mathcal G_{i_\ell}\circ\dots\circ\mathcal G_{i_1}(\rho)\big] \, .
\end{equation}
So, we have the following estimation problem. 
We choose a set of gate sequences $I = \Set{\vec i}$ and associated shot numbers $(m_{\vec i})_{\vec i\in I}$. 
By running the quantum experiment we then record $m_{\vec i}$ samples from the distribution \eqref{eq:BornProb} resulting in empirical estimates $\hat p_{j|\vec i}$ for those Born probabilities. 
From $\big(\hat p_{j|\vec i}\big)_{j,\,\vec i\in I}$, we would then like to calculate an estimate $\hat{\mathcal{X}}$ of $\mathcal{X}$. 

The mGST framework \cite{brieger2023} solves this problem for flexibly
chosen gate sequences $I = \Set{\vec i}$, e.g., choosing the gate sequences randomly suffices. 
Moreover, mGST allows restricting the (Kraus) ranks of the elements of $\mathcal X$, resulting in a compressed reconstruction $\hat{\mathcal X}$. 
This compressive \ac{GST} allows reducing the number of gate sequences in $I$ as well as the classical computation time. 

Since all outcome probabilities \eqref{eq:BornProb} are invariant under gauge transformations
$\rho\mapsto\mathcal T^{-1}(\rho)$, 
$\mathcal G_i\mapsto\mathcal T^{-1}\circ\mathcal G_i\circ\mathcal T$, 
$E_j\mapsto\mathcal T^{\dagger}(E_j)$ for any invertible super-operator $\mathcal T$,
gauge-dependent quantities (such as the target gate set $\mathcal X$) are only meaningful once a gauge $\mathcal T$ is fixed.
For \ac{CPT} gate sets the physical gauge freedom can practically be restricted to unitary channels~\cite{brieger2023}. 
Accordingly, we fix the gauge by optimizing over the unitary gauge group, minimizing a weighted Frobenius distance to the target gate set using the \texttt{pyGSTi} gauge-optimization routine~\cite{pygsti2020}.
The weights correspond to how much we trust the operations: 
the identity gate is weighted strongest, the local rotations intermediately, the entangling gate weaker, and the \ac{SPAM} components the least. 
Consequently, frame-dependent quantities such as the rotation-axis coefficients $h_P$ and the diamond distances are reported in the frame of the local gates, which is the operationally relevant frame for calibration, whereas the unitarity is gauge invariant. 

Uncertainties are obtained by non-parametric bootstrapping, as in Brieger's thesis \cite[Section~3.2]{brieger2024thesis}: 
From the empirical estimates $\big(\hat p_{j|\vec i}\big)_{j,\,\vec i\in I}$ obtained experimentally
, we draw $m$ measurement outcomes for each sequence $\vec i\in I$, which again result in new empirical distributions $\big(\hat p_{j|\vec i}^{(1)}\big)_{j,\,\vec i\in I}$. 
We do this $N$ times and from the resulting distributions we obtain $N$ mGST estimates. 
They are then used to create the 95\% confidence intervals. 

All mGST reconstructions are initialized with a perturbation of the target gate set, as follows. 
Each perturbed channel is obtained as a composition of the target unitary with a subsequent noise channel. 
The noise channel of Kraus rank $r_K$ is obtained by drawing a Hamiltonian generator $H$ on a larger Hilbert space $(\CC^2)^{\otimes n}\otimes \CC^{r_K}$ from the Gaussian unitary ensemble, normalizing it to operator norm so that $\norm{H} = 1/5$, and taking the corresponding unitary $\e^{\i H}$. 
Then we obtain the noise channel by applying $\e^{\i H}$ to $\ket 0\in \CC^{r_K}$ on the second system and tracing it out. 
Finally, the reported gate sets are obtained from the mGST estimates using gauge-optimization with \texttt{pyGSTi}~\cite{pygsti2020}.

\paragraph{Gate set definitions and figures of merit}
Throughout this work, we use the following notations for the single and two-qubit gates,
\begin{equation}
    \label{eq:gatenotation}
    P=\e^{-\i\frac{\pi}{2}P},\ 
    \sqrt{P}=\e^{-\i\frac{\pi}{4}P},\ 
    R_{ZZ}(-\frac{\pi}{2} )=\e^{\i\frac{\pi}{4}ZZ}, P\in\{X,Y\}.
\end{equation}
The identity gate $I$ is not physically implemented as a delay, but it is skipped. It is mainly used as a convergence check of the protocol. 

All reconstructions are reported in terms of four metrics.
\begin{compactenum}[(i)] 
\item The \emph{diamond distance} $\tfrac12\norm{\mathcal U_i - \hat{\mathcal G}_i}_\diamond$ between the target channel $\mathcal U_i$ and its estimate $\hat{\mathcal G}_i$ bounds the worst-case distinguishability of the two channels in a single use.
For unitary channels it has the closed form given in \cref{app:errmeasures}.
\item The \emph{unitarity}~\cite{wallman2015} $u(\hat{\mathcal G}_i)$ is the purity of the unital block of the \ac{PTM}.
It is gauge invariant and isolates the incoherent part of the error.
\item We use the leading rank-1 part of the \ac{GST} estimate to parametrize the \emph{rotation-axis coefficients} $h_P$. 
That is, we write the corresponding unitary as $\hat U = \exp[-\i\frac{\pi}{2}\sum_P h_P P]$ with $P$ running over the $n$-qubit Pauli operators. 
An ideal $R_{ZZ}(-\pi/2)$ has $h_{ZZ} = -1/2$ and an ideal $X$ gate has $h_X = 1$.
Coherent errors appear as deviations $h_P - h_P^{\mathrm{target}}$ and can be identified by the generator of the error. 
The $h_P$ and the diamond distance are frame dependent and are reported in the gauge fixed above; the unitarity is not.
\item The \emph{concurance} \cite{wootters1998} is used as an entanglement measure. Given the two qubit density matrix $\rho$ and is spin-flipped counterpart $\tilde{\rho}=(Y\otimes Y)\rho^*( Y\otimes Y)$. The concurance is defined as $C=\text{max}(0,\lambda_1-\lambda_2-\lambda_3-\lambda_4)$, where $\lambda_i$ are the eigenvalues of the matrix $\sqrt{\sqrt{\rho}\tilde{\rho}\sqrt{\rho}}$ ordered from largest to smallest.   
\end{compactenum}

\section{Measurement: initial experiment with an under-rotated entangling gate} \label{sec:experiment}
We now apply mGST to the \ac{UR}-decoupled two-qubit gate.
This is the first experimental realization of compressive \ac{GST} beyond proof-of-principle.
Compressive \ac{GST} has previously been reported in the thesis \cite{brieger2024thesis}. However, the results were not benchmarked and validated against theoretical predictions, limiting their
diagnostic value. Furthermore, they were not used in follow-up experiments to
optimize the gate performance.

The reconstruction pipeline was first calibrated by simulations estimating the
required resources for reliable estimation and then benchmarked on a
single-qubit register, where deliberately injected pulse-area and detuning
errors are recovered with the predicted magnitude and operator content
(\cref{app:1Q}).

\begin{figure}[!tbp]
	\centering
	\includegraphics[width=0.40\linewidth]{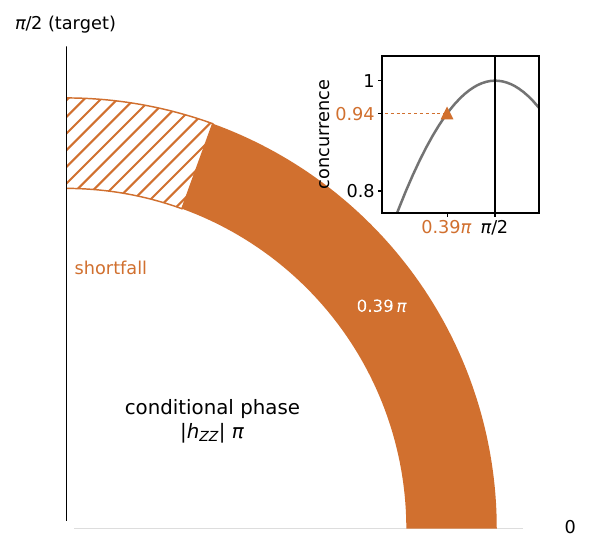}
	\caption{Conditional phase of the \ac{UR}-decoupled entangling gate reconstructed by mGST. The filled arc is the measured $|h_{ZZ}| \,\pi$, the vertical line is the maximally entangling value, $\pi/2$, and the hatched wedge is the shortfall. Inset: concurrence generated from a product input state as a function of the conditional phase, zoomed on the maximum; the measured phase and the resulting concurrence are marked on the two axes.}
	\label{fig:angle_error}
\end{figure}

We now apply it to the two-qubit gate set \eqref{eq:gatenotation}, 
where the entangling gate is assumed to be implemented as a free evolution under $H_{ZZ}$. 
The gate duration is set by the bare coupling, $J\,T^{\mathrm{ideal}}_{\mathrm{gate}}=-\pi/2$.
The reconstructed conditional phase, $h_{ZZ} \pi=-0.390(4) \pi$, falls short of the maximally entangling value by more than $20\%$ and well outside the $95\%$ confidence interval of the estimation (\cref{fig:angle_error}). This under-rotation is the dominant error of the entangling gate. The full reconstruction is shown later in \cref{fig:mGST_2Q_summary}.  

A dominant entangling angle error with low single-qubit gate errors suggests that our estimation of the effective interaction strength $J$ and the gate duration that stems from it are faulty. \Cref{sec:theory} shows that the finite duration of the decoupling pulses accounts for this deficit and predicts further error terms (validated in \cref{sec:validation_mgst}).

\section{Model: the finite duration of the decoupling pulses} \label{sec:theory}
The measurement of \cref{sec:experiment} shows that the conditional phase accumulates more slowly than the bare coupling $J$ predicts.
For ideal, instantaneous pulses, however, the decoupling sequence leaves $H_{ZZ}$ unchanged.
In the following we show that this can be explained by the finite duration of the decoupling pulses. 
We first derive the effective interaction during a pulse (\cref{subsec:j_coupling}).
Then we compute the average Hamiltonian of a full \ac{UR} sequence and obtain the two consequences for the gate, a renormalized coupling and parasitic exchange terms (\cref{subsec:consequences}).

\subsection{Effective coupling during a pulse}\label{subsec:j_coupling}
In following, we derive an effective Hamiltonian \cite{James2007} for the J coupling during a pulse. The interaction picture frame changes are similiar to \cite{Nunnerich2025} where they are more detailed.

The Hamiltonian of a system of $n$ ions trapped in a harmonic potential, driven on-resonance under a static magnetic field gradient, is given by
\begin{equation}
    H=\sum_{i=1}^n \frac{\omega_0^{(i)}}{2}Z_i+\Omega_i\cos\left(\omega_0^{(i)} t+\phi_i\right)X_i+\sum_{k=1}^n\nu_k b_k^\dagger b_k+\sum_{i,k=1}^{n}\frac{\eta_{ik}\nu_k}{2}Z_i\left(b_k+b_k^\dagger\right),
\end{equation}
where $\omega_0^{(i)}$ is the resonance frequency of the $i$-th ion, $\nu_k$ is the frequency of the $k$-th phononic mode, $b_k/b_k^\dagger$ is the annihilation/creation operator of the $k$-th phononic mode, $\Omega_i$ is the Rabi frequency of the microwave drive, $\phi_i$ is the phase of the drive and $\eta_{ik}$ is the effective Lamb-Dicke parameter coupling ion $i$ to mode $k$ via the magnetic field gradient \cite{mintert2001}.
Moving to the interaction picture of the free Hamiltonian of the ions and the phonons, $\omega_0^{(i)}Z_i/2+\nu_i b_i^\dagger b_i$ and taking the rotating wave approximation $|\Omega_i|\ll\omega_0^{(i)}$, yields the Hamiltonian \cite{Nunnerich2025}
\begin{equation}
    H_I=\sum_{i=1}^n \frac{\Omega_i}{2}\left( X_i\cos\phi_i+Y_i\sin\phi_i\right)+\sum_{i,k=1}^{n}\frac{\eta_{ik}\nu_k}{2}Z_i\left(b_k\e^{-\i\nu_k t}+b_k^\dagger \e^{\i\nu_k t}\right).\label{eq:Hamiltonian_I}
\end{equation}
Without loss of generality, we can set $\phi_i=0$ for a single pulse, as it is equivalent to a rotation around $Z_i$. 
Let us assume $\Omega_i=\Omega$ for simplicity.
Then the Hamiltonian \eqref{eq:Hamiltonian_I} is reduced to
\begin{equation}
    H_I=\sum_{i=1}^n \frac{\Omega}{2}\ X_i+\sum_{k=1}^{n}\frac{\eta_{ik}\nu_k}{2}Z_i\left(b_k\e^{-\i\nu_k t}+b_k^\dagger \e^{\i\nu_k t}\right).\label{eq:Hamiltonian_I_red}
\end{equation}

At Rabi frequency $\Omega=0$, assuming $\eta_{ij}\ll1$, the phonons mediate an effective Ising-type interaction, given by 
\begin{equation}
    H_{\textrm{eff}}(\Omega=0)=\sum_i\sum_{j>i}\frac{J_{ij}}{2}Z_iZ_j, \quad J_{ij}=-\sum_{k=1}^n\eta_{ik}\eta_{jk}\nu_k,
    \label{eq:magic_ham}
\end{equation}
which is the well-known J coupling Hamiltonian. 

However, for $\Omega\neq0$ and specifically for $\Omega\gtrsim \abs{J_{ij}}$, the interaction changes during the pulse. 
Defining the dressed operators as $\tilde{Z}_i=X_i,\ \tilde X_i=-Z_i, \tilde Y_i = Y_i$,
and $\tilde S_i^\pm=\big(\tilde X_i\pm\i \tilde Y_i\big)/2$, the Hamiltonian \eqref{eq:Hamiltonian_I_red}, in the toggling frame of the drive can be written as
\begin{equation}
H_{II}=\sum_{i,k=1}^{n}\frac{\eta_{ik}\nu_k}{2}\left(\tilde S_i^+ b_k\e^{-\i(\nu_k-\Omega) t}+\tilde S_i^- b_k\e^{-\i(\nu_k+\Omega) t}+\textrm{h.c.}\right). 
\end{equation}
The effective Hamiltonian of the 2-qubit interaction is then
\begin{equation}
    H_{\textrm{eff}}(\Omega,\phi_i=0)
    =
    \sum_{j>i} \tilde J_{ij} \left(\tilde S_i^+\tilde S_j^- + \tilde S_i^-\tilde S_j^+\right)
    =
    \sum_{j>i} \frac{\tilde J_{ij}}{2} \left(Z_iZ_j + Y_iY_j\right),
    \label{eq:Effective_Hamiltonian_X}
\end{equation}
where 
\begin{equation}
    \tilde{J}_{ij}=-\frac{1}{2}\sum_k \frac{\eta_{ik}\eta_{jk}\nu_k}{1-\left(\Omega/\nu_k\right)^2}.
    \label{eq:J_renormalization}
\end{equation}
Therefore, a finite pulse, with amplitude 
$\Omega<\nu_k$, changes the interaction during the pulse both in terms of its operator content and the effective interaction strength. 
When using the two qubit interaction in the context of an entangling gate, these two consequences affect the gate in a different manner -- the drive effectively renormalizes the J coupling strength and changes the time at which an entangling gate is realized between ions $i$ and $j$ to $\frac{\pi}{2\tilde J_{ij}}$, while the change in the effective operator during the pulse creates erroneous 2-qubit terms that are activated only during the pulse application.

Repeating the derivation, when the pulses are applied in the $\hat y$ direction, the effective Hamiltonian changes to 
\begin{equation}
    H_{\textrm{eff}}(\Omega,\phi_i=\frac{\pi}{2})=\sum_{j>i} \frac{\tilde J_{ij}}{2} \left(Z_iZ_j + X_iX_j\right).
    \label{eq:Effective_Hamiltonian_Y}
\end{equation}

Note, that in \cref{eq:J_renormalization,eq:Effective_Hamiltonian_Y} we have disregarded additional qubit-phonon terms, that can be refocused by the choice of the \ac{DD} sequence.

\subsection{Consequences for the decoupled entangling gate} \label{subsec:consequences}
We move from a single pulse to the context of a 2-qubit entangling gate, where a \ac{DD} sequence is applied to the ions. 
We use the previous sections' results to construct an effective Hamiltonian after the application of a \ac{DD} sequence. 

Assuming that we apply a \ac{DD} sequence consisting only of $X$ and $Y$ $\pi$-pulses, by \cref{eq:Effective_Hamiltonian_X,eq:Effective_Hamiltonian_Y}, the first-order effective Hamiltonian in the $J$ coupling is of the form
\begin{equation}
    \overline H^{(0)}_{\mathrm{UR}}
    =
    \frac{1}{2}\sum_{i<j} J_{ij}
    \left(
    A_{ZZ}Z_iZ_j+A_{XX}X_iX_j+A_{YY}Y_iY_j
    \right),
    \label{eq:hamiltonian_0th_AHT}
\end{equation}
with $A_{ZZ},A_{XX},A_{YY}$ the first order expansion coefficients. 

In \cref{app:AHT} the coefficients $A_{ZZ},A_{XX},A_{YY}$ are derived to leading order in the limit $\Omega_i\ll\nu_j\ \forall i,j$.
In \cref{app:couplings}, we show that, in fact, for any \ac{UR} sequence with \emph{non-instantaneous} pulses of duration $\epsilon=\pi/\Omega$, these are the leading order terms in the J-coupling. Other terms might arise when applying different sequences, at higher orders.

More quantitatively, the renormalization of the J coupling \eqref{eq:J_renormalization} predicts an elongation of the gate time. 
The expected gate time in the limit of instantaneous pulses is defined by the accumulated phase
$J\cdot T_{\textrm{gate}}^{\textrm{ideal}}=-\frac{\pi}{2}$.
However, accounting for the finite pulses we obtain a correction 
to this gate time,
\begin{equation}
    JT_{\textrm{gate}}^{\textrm{corrected}}=-\frac{\pi}{2}+\left(J-\tilde J \right)\frac{N_p\pi}{\Omega},
    \label{eq:gate_time_correction}
\end{equation}
where $N_p$ is the total number of pulses and $\frac{N_p\pi}{\Omega}$ is then
the total time spent during pulses in the repeated application of the \ac{DD}
sequence. Note, that since $\tilde J > J$ the extra term elongates the gate time
by $\left( 1 - \tilde J/J \right)\frac{N_p\pi}{\Omega}$. Specifically, not
accounting for the time correction results in an under rotation of the
conditional phase by
$\left( J - \tilde J \right)\frac{N_p\pi}{\Omega} \approx 0.053 \cdot \pi$, for
the $14\times\UR{8}$ sequence used in the experiment.
This predicts a conditional phase of $-0.447\pi$ at the uncorrected gate time, which still exceeds the measured $-0.390\pi$ by $0.057\pi$, see \cref{fig:angle_error}.
Note, that some discrepancy is expected, as we have
observable non-unitarity in the experiment (see \cref{app:mGST}), which shows that the
rank-1 estimate is only indicative of an error.

\section{Correction: the sign-patterned exchange-eliminating layer (SPELL)} \label{sec:hadamard}

We now present the \ac{SPELL} scheme, which refocuses the parasitic two-qubit interactions while conserving the desired $ZZ$ terms via a layer of virtual $Z$ gates, at no cost for gate time and performance.

The transverse terms can be removed by inserting the \ac{SPELL} layer \emph{between} \ac{UR} sequences. 
This is a rotated analogue of the sign-matrix construction used by Leung for decoupling (and selective recoupling) with Hadamard matrices~\cite{leung2002}.
In that framework, each of the $m$ successive \ac{UR} sequences, labeled by $a=1,\dots,m$, is conjugated by a layer of Pauli operators, with $P_{i,a}$ acting on qubit $i$.
We define sign matrices $S_w\in\{\pm1\}^{n\times m}$ for $w\in\{x,y,z\}$ by
\begin{equation}\label{eq:def:W_matrix}
    P_{i,a}^\dagger\, W_i\, P_{i,a} = (S_w)_{i,a}\, W_i,
    \qquad W\in\{X,Y,Z\},
\end{equation}
that is, $(S_w)_{i,a}$ is the sign that the Pauli $W_i$ acquires in the $a$-th sequence.

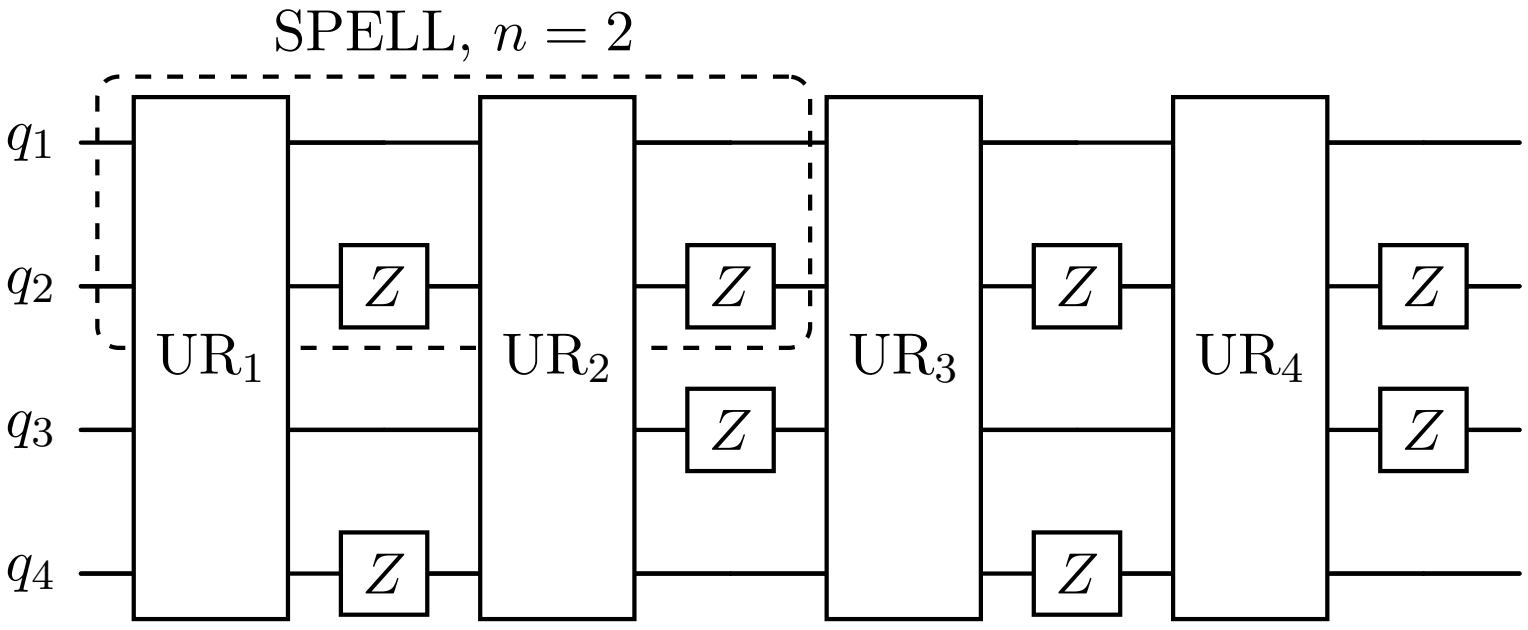
\begin{figure*}
	\centering
	\begin{quantikz}[row sep={0.95cm,between origins}, column sep=0.35cm]
	\lstick{$q_1$} & \gate[4]{\mathrm{UR}_1}\gategroup[2,steps=4,style={dashed,rounded corners,inner xsep=3pt,inner ysep=0pt},background,label style={label position=above,anchor=south,yshift=-0.25cm}]{\ac{SPELL}, $n=2$}
	               & \qw      & \gate[4]{\mathrm{UR}_2} & \qw      & \gate[4]{\mathrm{UR}_3} & \qw      & \gate[4]{\mathrm{UR}_4} & \qw      & \qw \\
	\lstick{$q_2$} & \qw      & \gate{Z} & \qw                     & \gate{Z} & \qw                     & \gate{Z} & \qw                     & \gate{Z} & \qw \\
	\lstick{$q_3$} & \qw      & \qw      & \qw                     & \gate{Z} & \qw                     & \qw      & \qw                     & \gate{Z} & \qw \\
	\lstick{$q_4$} & \qw      & \gate{Z} & \qw                     & \qw      & \qw                     & \gate{Z} & \qw                     & \qw      & \qw
	\end{quantikz}
	\caption{\label{fig:DDwZ}%
  Example of \ac{SPELL} for 4 qubits with a decoupling sequence given by the sign matrix \cref{eq:S_4qb}. 
  Each $\mathrm{UR}_a$ block is conjugated by $\prod_{j:s_{j,a}=-1} Z_j$ and multiplying neighbouring $Z$ matrices yields the circuit. 
  The dashed box marks the subcircuit implementing \ac{SPELL} for $n=2$, i.e., the minimal sign matrix $\big(\begin{smallmatrix}+&+\\ +&-\end{smallmatrix}\big)$ on qubits $q_1,q_2$ and blocks $1,2$.
  }
\end{figure*}

In the notation of this generalized framework, our construction is the special case
\begin{equation}
    S_x=S_y=S,
    \qquad
    S_z=\mathbf 1_{n\times m},
\end{equation}
where $\mathbf 1_{n\times m}$ is the all-ones matrix. 
This special case satisfies the constraint
\begin{equation}
    S_x\odot S_y=S_z , 
\end{equation}
where $\odot$ denotes the (entry-wise) Hadamard product. 
The virtual $Z$ conjugations commute with every $Z_i$, so no $Z$ operator acquires a sign leading to $S_z=\mathbf 1_{n\times m}$. 
The $n\times m$ matrix $S$ has non-trivial entries $s_{i,a}=\pm1$ according to \cref{eq:def:W_matrix}, where $i$ labels the qubit and $a$ labels the gap between the $a$-th and $(a+1)$-th \ac{UR} sequence. 
It determines where the following virtual $Z$ refocusing is applied
\begin{equation}\label{eq:D_a}
    D_a
    =
    \prod_{j=1}^n
    \exp\left[-\i \frac{\pi(1-s_{j,a})}{4}Z_j\right].
\end{equation}
For $s_{j,a}=+1$ the matrix exponential is the identity, while for $s_{j,a}=-1$ it is $-\i Z_j$, up to a phase.
Here, \emph{virtual} means that the $Z$ rotation is not applied as a physical pulse but as a shift of the phase reference of all subsequent drive pulses in software; it is therefore exact and takes zero time~\cite{mckay2017}.
Hence, 
\begin{equation}\label{eq:def:Ds}
    D_a^\dagger X_jD_a=s_{j,a}X_j,
    \qquad
    D_a^\dagger Y_jD_a=s_{j,a}Y_j,
    \qquad
    D_a^\dagger Z_jD_a=Z_j .
\end{equation}
Thus, the effective Hamiltonian for the $Z$-conjugated \ac{UR} sequence $a$ is
\begin{equation}
\begin{split}
    \overline H_a^{(0)}
    &=D_a^\dagger\overline H^{(0)}_{\mathrm{UR}}D_a
    \\
    &=
    \frac{1}{2}\sum_{i<j}J_{ij}
    \left[
    A_{ZZ}Z_iZ_j
    +A_{XX}s_{i,a}s_{j,a}X_iX_j
    +A_{YY}s_{i,a}s_{j,a}Y_iY_j
    \right].
\end{split}
\end{equation}
The virtual $Z$ operations therefore do not affect the desired $ZZ$ terms, whereas the terms $XX$ and $YY$ receive a factor $s_{i,a}s_{j,a}$. Conjugating $m$ \ac{UR}-sequences this way, we obtain for the first-order average Hamiltonian 
\begin{eqnarray}
    \overline H^{(0)}_{\mathrm{outer}}
     &=& \frac{1}{m}\sum_{a=1}^m\overline H_a^{(0)} \nonumber\\
     &=&\frac{1}{2}\sum_{i<j}J_{ij}\Bigg[A_{ZZ}Z_iZ_j\nonumber\\
    	&+&A_{XX}\left(\frac{1}{m}\sum_{a=1}^ms_{i,a}s_{j,a}\right)X_iX_j
    	+A_{YY}\left(\frac{1}{m}\sum_{a=1}^ms_{i,a}s_{j,a}\right)Y_iY_j
    	\Bigg],
    	\label{eq:dec_hamiltonian_0th_AHT}
\end{eqnarray}
where again we kept only the leading order in $J_{ij}$.
Therefore, decoupling is achieved if the rows of $S$ are pairwise orthogonal:
\begin{equation}
    \sum_{a=1}^m s_{i,a}s_{j,a}=0,
    \qquad \forall i\neq j .
\end{equation}
A common choice for $S$ is $n$ distinct rows of a Hadamard matrix~\cite{leung2002,jones1999}. 
For example, for $n=4$ ions, we can choose 
\begin{equation}
    S=
    \begin{pmatrix}
    +&+&+&+\\
    +&-&+&-\\
    +&+&-&-\\
    +&-&-&+
    \end{pmatrix},
	\label{eq:S_4qb}
\end{equation}
which is the Sylvester construction. 
Each column specifies how the $a$th \ac{UR} sequence is conjugated by virtual $Z$-gates $D_a$ corresponding to that column. 
The construction extends to arbitrary $n$ by choosing a Hadamard matrix of the smallest possible order $m \geq n$. 
\Cref{fig:DDwZ} shows the corresponding circuit for \ac{SPELL}. 

\section{Validation via compressive gate set tomography} \label{sec:validation_mgst}
\begin{figure*}[!tbp]
	\centering
	\includegraphics[width=\linewidth]{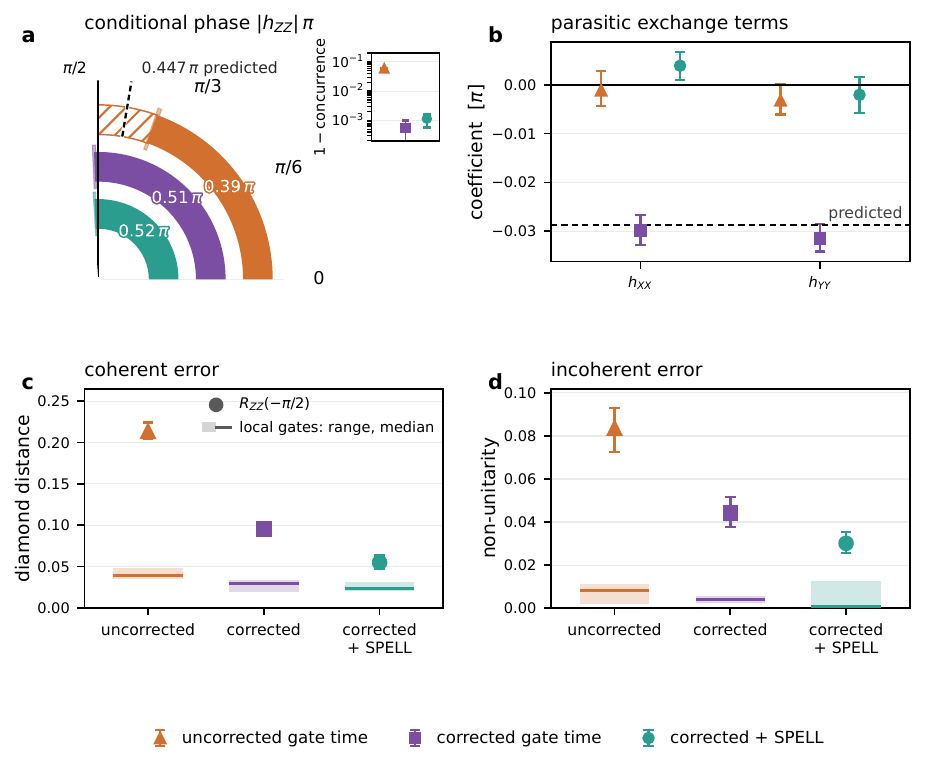}
	\caption{\textbf{Diagnosis and repair of the decoupled entangling gate using mGST}
	(a) Conditional phase $|h_{ZZ}|$ for the three configurations, drawn as in \cref{fig:angle_error}. The vertical line is the maximally entangling value and the hatched wedge the shortfall of the uncorrected gate. The pale band at each arc end is the $95\%$ bootstrap interval. The dashed radial line, labelled with its value, marks the phase predicted for the uncorrected gate time, \cref{eq:gate_time_correction}. Inset: the corresponding deficit in generated concurrence, $1-C$, on a logarithmic scale.
	(b) Parasitic exchange coefficients, apparent only when \ac{SPELL} is absent. The dashed line is the predicted magnitude $\tilde J N_p\pi/(2\Omega)$.
	(c),(d) Coherent and incoherent error against configuration: the marker is the entangling gate, the shaded band is the range spanned by the five 1-qubit gates and the horizontal line their median. The local gates are unaffected by \ac{SPELL}, as expected. Per-gate values are tabulated in \cref{app:mGST}.
	The "uncorrected" data set was taken with \ac{SPELL} active, which leaves $h_{ZZ}$ invariant.}
	\label{fig:mGST_2Q_summary}
\end{figure*}

\begin{figure*}[!tbp]
    \centering
    \includegraphics[width=\linewidth]{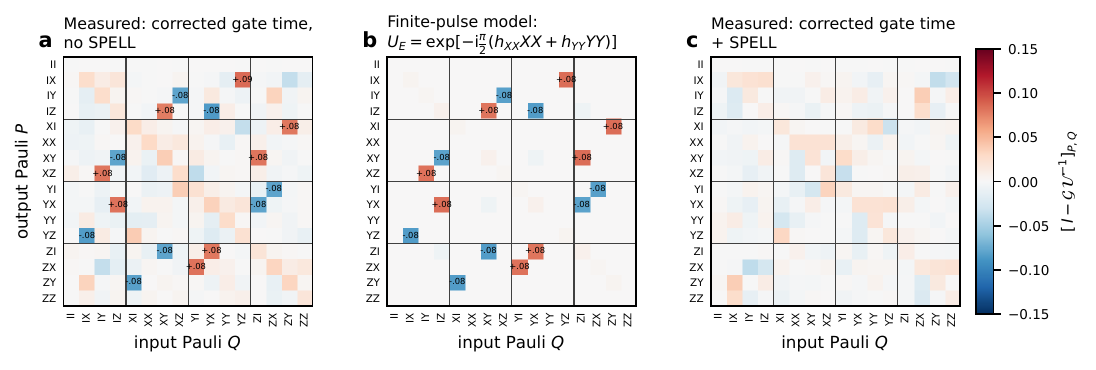}
    \caption{\textbf{\Ac{PTM} representation of the error channel}
    	The \ac{PTM} sign pattern for
    (a) the measured entangling gate error channel when the time correction is applied without \ac{SPELL}.
    (b) the parameter-free error model of \cref{eq:ptm_error_channel_model}, $U_E=\exp[-\mathrm{i}\frac{\pi}{2}(h_{XX}XX+h_{YY}YY)]$, evaluated at the measured $h_{XX},h_{YY}$ of \cref{fig:mGST_2Q_summary}b.
    (c) the measured entangling gate error channel with the time correction and \ac{SPELL}  applied. The errors apparent without \ac{SPELL} match the predicted model and are suppressed when \ac{SPELL} is applied.
    The full reconstructions are shown in \cref{fig:PTM_comparison_NoZ_vs_Z}.}
    \label{fig:PTM}
\end{figure*}

Two predictions follow from the model of \cref{sec:theory}.
Lengthening the gate time by $(1-\tilde J/J)N_p\pi/\Omega$ restores the conditional phase to $-\pi/2$.
The residual coherent error is then dominated by an $XX+YY$ exchange term of magnitude $\tilde J N_p\pi/(2\Omega)=-0.0288\pi$, which \ac{SPELL} (\cref{sec:hadamard}) removes without affecting the $ZZ$ interaction. 
We test both by repeating the two-qubit mGST measurement in three configurations: using the uncorrected gate time with \ac{SPELL}, using the corrected gate time without \ac{SPELL}, and using the corrected gate time with \ac{SPELL}. The SPELL is implemented as the dashed section of \cref{fig:DDwZ}. 
\Cref{fig:mGST_2Q_summary} summarizes the three reconstructions and \cref{fig:PTM} shows the corresponding error channels.

These three combinations validate our theoretical model. 
We observe (\Cref{fig:mGST_2Q_summary}a) that the time correction, due to the renormalization of the J coupling, restores the conditional phase and the realized rotation angle is much closer to the desired one.
Furthermore, without SPELL the predicted exchange terms appear with non-zero rotation axis coefficients in the rank-1 GST. Their predicted magnitude is within the error bar of the interaction estimated by mGST with the time correction. The layer removes them regardless of the time correction, see (\Cref{fig:mGST_2Q_summary}b).

\Cref{fig:PTM} shows the effect of \ac{SPELL} on the full error channel. 
We can write the reconstructed gate $\mathcal{G}$, 
its ideal implementation $\mathcal{U}$ and the error channel $\mathcal{G}\mathcal{U}^{-1}$ in the Pauli basis. 
For any superoperator $\mathcal O$ we use the expansion 
\begin{equation}
\mathcal{O} = \frac{1}{2^n} \sum_{a,a^\prime} O_{a,a^\prime} \opketbra{P_{a}}{P_{a^\prime}}
\end{equation}
with the \ac{PTM} elements 
\begin{equation}
\begin{aligned}
O_{a,a^\prime} 
&= 
\frac{1}{2^n} \opsandwich{P_a}{\mathcal{O}}{P_{a^\prime}} 
\\
&= 
\frac{1}{2^n} \opbraket{P_a}{\mathcal O(P_{a^\prime})}\coloneqq \frac{1}{2^n}\Tr[P_a \mathcal O(P_{a'})]
\end{aligned}
\end{equation}
in terms of the $2^{2n}$ Pauli matrices $P_a$ labelled by $a$; we used the double-angle brakets to denote the Hilbert-Schmidt inner product.
In \cref{fig:PTM} we show the experimental outcome as colormap of the \ac{PTM} for the quantity $\mathcal{G}\mathcal{U}^{-1}$ in the non-decoupled (\cref{fig:PTM}a) and decoupled case (\cref{fig:PTM}c), respectively, demonstrating the success of our method.
The influence of non-zero pulse-width errors is well described by the unitary channel with \ac{PTM}
\begin{equation}
	\mathcal{E}_{a,a^\prime}=  \frac{1}{4}\opbraket{P_a}{U_E P_{a^\prime} U_E^\dagger}\qquad\mathrm{ where }\qquad U_E = \e^{-\i\frac{\pi}{2} h_{XX} XX-\i\frac{\pi}{2} h_{YY} YY}\,,
	\label{eq:ptm_error_channel_model}
\end{equation}
with its characteristic pattern shown in \cref{fig:PTM}b. The full results of the 2-qubit mGST analysis are listed in \cref{app:mGST}.

\FloatBarrier
\section{SPELL in practice: leakage-reduced phase estimation} \label{sec:validation_rpe}
The two-qubit mGST reconstructions of \cref{sec:validation_mgst} give a complete and self-consistent picture of the gate set characterization. 
To show the value of \ac{SPELL} in a practical application, we turn to \ac{RPE}~\cite{kimmel2015,rudinger2025}.
Instead of reconstructing a gate set, \ac{RPE} estimates a single eigenphase difference of a given unitary, with an error that is robust to \ac{SPAM} and can decrease inversely with the circuit depth, i.e., at the Heisenberg limit. 
Because the phase is read out after post-selection on a two-dimensional eigenspace, errors that drive the state out of this subspace mainly lower the statistical efficiency: they reduce the fraction of usable shots and the contrast. 
The parasitic exchange terms of \cref{sec:theory} are errors of this kind.
Hence, \ac{RPE} serves two purposes here: it further validates \ac{SPELL} on two- and four-ion registers, and it shows a practical benefit, namely that \ac{SPELL} retains more of the measured shots and thereby improves the statistical efficiency of the calibration. 
We start with briefly recalling the main outline of \ac{RPE} and provide a more comprehensive summary in \cref{app:rpe_method}.

Given a unitary $U$ and two of its eigenstates $\ket{E_a},\ket{E_b}$ with eigenphases $\phi_a,\phi_b$, \ac{RPE} estimates $\Delta_{ab}=\phi_a-\phi_b$ from repeated applications $U^k$ to the superposition $\ket{x^+}=(\ket{E_a}+\ket{E_b})/\sqrt2$, which ideally stays in the eigenspace $\mathcal V$
\begin{equation}
  \mathcal V=\mathrm{Span}\{\ket{E_a},\ket{E_b}\}\quad\textrm{ with projector }\quad\Pi_{\mathcal V}=\ketbra{E_a}{E_a}+\ketbra{E_b}{E_b}\,.
  \label{eq:subspace}
\end{equation}
The relative phase $k\Delta_{ab}$ after $k$ applications of the unitary $U$ is read out from the populations $n^\pm_{x}(k) = \langle \ketbra{x^\pm}{x^\pm}\rangle$ and $n^\pm_{y}(k)=\langle\ketbra{y^\pm}{y^\pm}\rangle$ of the states $|x^\pm\rangle = (\ket{E_a}\pm\ket{E_b})/\sqrt2$ and $|y^\pm\rangle = (\ket{E_a}\pm\i\ket{E_b})/\sqrt2$, measured in independent experiments. In particular, if we perform a series of such pair-wise experiments for varying $k$ and of finite shot count $n_s$, we obtain the finite-sample estimates
\begin{equation}
	\widehat{\cos(k\Delta_{ab})}=\frac{\hat{n}_x^+(k)-\hat{n}_x^-(k)}{\hat{n}_x^+(k)+\hat{n}_x^-(k)},
	\qquad
	\widehat{\sin(k\Delta_{ab})}=\frac{\hat{n}_y^-(k)-\hat{n}_y^+(k)}{\hat{n}_y^+(k)+\hat{n}_y^-(k)}.
	\label{eq:rpe_main_est}
\end{equation}
If we denote by $\hat{n}_{\mathcal{V}}(k)$ and $\hat{n}_{\mathcal{V}_{\perp}}(k)$ the resulting fraction of shots within the subspace and outside the subspace $\mathcal{V}$, respectively, we note that $\hat{n}_{\mathcal{V}}(k)= \widehat{\langle \Pi_{\mathcal V}(k) \rangle} = \hat{n}_{x/y}^+(k)+\hat{n}_{x/y}^-(k)$ which enters the estimators in \cref{eq:rpe_main_est} after post-selection. Consequently, errors driving the state out of $\mathcal V$ reduce both the usable shot fraction and the in-subspace contrast, and thereby the statistical efficiency of the protocol.

If we now turn back to our concrete example of \ac{SPELL} with the average Hamiltonian \cref{eq:hamiltonian_0th_AHT} under the influence of non-zero pulse width errors and its decoupled version \cref{eq:dec_hamiltonian_0th_AHT}, respectively, we can apply this scheme to reduce unitary errors in the \ac{RPE} protocol. 
In particular, consider the unitaries $U_{2}(T)$ and $U_4(T)$ given by
\begin{equation}
	\begin{aligned}
U_2^{(i,j)}(T) = \exp(-\i \frac{T}{2} J_{ij}Z_iZ_j),\qquad U_2(T)=U_2^{(0,1)}(T), \qquad U_4(T) = U_2^{(0,1)}(T)\otimes U_2^{(2,3)}(T)\,
	\end{aligned}
	\label{eq:rpe_unitaries}
\end{equation}
with the corresponding circuit diagrams shown in \cref{fig:RPE_2_and_4}.
Implementing these unitaries in the \ac{MAGIC} scheme ideally corresponds to time evolution under the \ac{MAGIC} Hamiltonian,~\cref{eq:magic_ham}, for $n_q=2$ and $n_q = 4$, respectively. 
 Supplementing this Hamiltonian by application of \ac{DD} during the time evolution, changes the Hamiltonian to \cref{eq:hamiltonian_0th_AHT} in zeroth-order \ac{AHT}. 
 In other words, due to non-zero pulse width errors alone, we implement unitaries $\tilde{U}_2(T)$ and $\tilde{U}_4(T)$ such that the initial state $\ket{x^+}$ is no longer a combination of eigenstates. 
 Mitigating this effect by \ac{SPELL}, we effectively achieve the evolution under the Hamiltonian \cref{eq:dec_hamiltonian_0th_AHT}, up to higher orders in the Magnus expansion. 
 
 \Cref{fig:rpe_subspace} shows the estimator $\widehat{\bigl\langle\Pi_{\mathcal V}(k)\bigr\rangle}$ of the subspace overlap \labelcref{eq:subspace}, as a function of the gate depth $k$ for systems with $n_q=2$ qubits (\cref{fig:rpe_subspace}a, $TJ=\pi/2$) and $n_q = 4$ qubits (\cref{fig:rpe_subspace}b, $TJ=\pi/4$). The experimental results (solid symbols) were obtained by evolving the initial states
\begin{equation}
	\ket{x_2^+} = \frac{1}{\sqrt{2}}(\ket{10}+\ket{11}),\qquad \ket{x_4^+} = \ket{x_2^+}\otimes \ket{x_2^+}
\end{equation}
of the two systems by repeated application of $U_i$ using SPELL and under $\tilde U_i$ in the non-decoupled case (baseline). In the absence of other coherent and incoherent errors, the \ac{AHT} prediction for the overlap is given by the red and grey dashed lines for the decoupled and non-decoupled unitaries, respectively. As visible, SPELL reduces leakage of the eigenspace $\mathcal{V}$ substantially which -- by means of \cref{eq:rpe_main_est} -- practically doubles the number of valid shots.

To describe the influence of errors beyond the coherent dynamics captured by \ac{AHT}, we adopt the phenomenological ansatz for the state at gate depth $k$
\begin{equation}
\rho_{\rm exp}(k) = c\e^{-ak}\rho_{\rm coh}(k) + (1-c\e^{-ak})I/d,
\label{eq:channel}
\end{equation}
which can be interpreted as a depolarization channel that takes into account \ac{SPAM} errors (given by $c$) and the coherent error in the non-decoupled case with Hilbert space dimension $d$. 
The overlap should hence be describable by
\begin{equation}
	\langle\Pi_{\mathcal V}(k)\rangle
	= \Tr(\Pi_{\mathcal V}\rho_{\rm exp}(k)) = c\e^{-ak}\Tr(\Pi_{\mathcal V}\rho_{\rm coh}(k)) + (1-c\e^{-ak})s_{\infty},
  \label{eq:subspace_ovlp}
\end{equation}
where $\Tr(\Pi_{\mathcal V}\rho_{\rm coh}(k))$ represents the \ac{AHT} prediction and $s_{\infty} =\Tr(\Pi_{\mathcal V})/d$. 
With the overlap $s_0$ after state preparation (SPAM constant), this justifies the following regression ansatz $s(k)$ for the estimator of the overlap $\Tr(\Pi_{\mathcal V}\rho_{\rm exp}(k))$ in \cref{eq:subspace_ovlp}
\begin{equation}
	s(k) = s_\infty + (s_0-s_\infty)\e^{-ak}\frac{\Tr(\Pi_{\mathcal V}\rho_{\rm coh}(k))-s_\infty}{1-s_\infty}\,.
	\label{eq:ovlp_fit} 
\end{equation}
The model describes the experimental data satisfactorily, as shown by the pale solid curves in \cref{fig:rpe_subspace}, with a full report of the fit results in \cref{tab:overlap_fit_results}.

\begin{figure*}[!tbp]
	\centering
	\resizebox{\linewidth}{!}{%
	\begin{quantikz}[row sep={0.9cm,between origins}]
	\lstick{$q_0$} & \gate[2]{\exp(-\i\tfrac{T}{2}J_{01}Z_0Z_1)} & \qw \\
	\lstick{$q_1$} & \qw & \qw
	\end{quantikz}%
	\hspace{1.2cm}%
	\begin{quantikz}[row sep={0.9cm,between origins}]
	\lstick{$q_0$} & \gate[2]{\exp(-\i\tfrac{T}{2}J_{01}Z_0Z_1)} & \qw \\
	\lstick{$q_1$} & \qw & \qw \\
	\lstick{$q_2$} & \gate[2]{\exp(-\i\tfrac{T}{2}J_{23}Z_2Z_3)} & \qw \\
	\lstick{$q_3$} & \qw & \qw
	\end{quantikz}%
	\hspace{1.2cm}%
	\begin{quantikz}[row sep={0.9cm,between origins}]
	\lstick{$q_0$} & \gate[4]{\e^{-\i\frac{T}{2}H_{ZZ}}} & \qw      & \gate[4]{\e^{-\i\frac{T}{2}H_{ZZ}}} & \qw      & \qw \\
	\lstick{$q_1$} & \qw                                & \qw      & \qw                                & \qw      & \qw \\
	\lstick{$q_2$} & \qw                                & \gate{X} & \qw                                & \gate{X} & \qw \\
	\lstick{$q_3$} & \qw                                & \gate{X} & \qw                                & \gate{X} & \qw
	\end{quantikz}%
	}
	\caption{\label{fig:RPE_2_and_4}%
  The unitaries \eqref{eq:rpe_unitaries} obtained from evolution under the $H_{ZZ}$ \ac{MAGIC} Hamiltonian \eqref{eq:HZZ}. 
  Left and center: the target unitaries $U_2(T)$ and $U_4(T)$, where $U_4(T)$ couples only the pairs $(q_0,q_1)$ and $(q_2,q_3)$. 
  Right: implementation of $U_4(T)$. 
  Since the \ac{MAGIC} interaction is always on, each half evolves under the full $H_{ZZ}$, including the cross couplings $J_{02},J_{03},J_{12},J_{13}$. The $X$ gates on $q_2,q_3$ reverse the sign of exactly these terms in the second half, so they cancel, while $Z_0Z_1$ and $Z_2Z_3$ are unaffected. 
  For $n_q=4$, the circuit diagram on the right yields the decoupled circuit for $U_4(T)$ (center).}
\end{figure*}
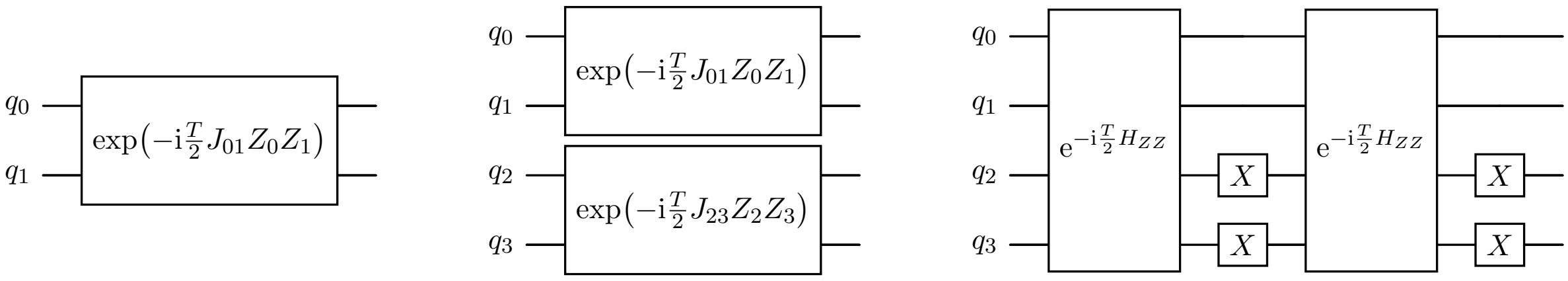
\begin{figure*}[!tbp]
	\centering
	\includegraphics[width=\linewidth]{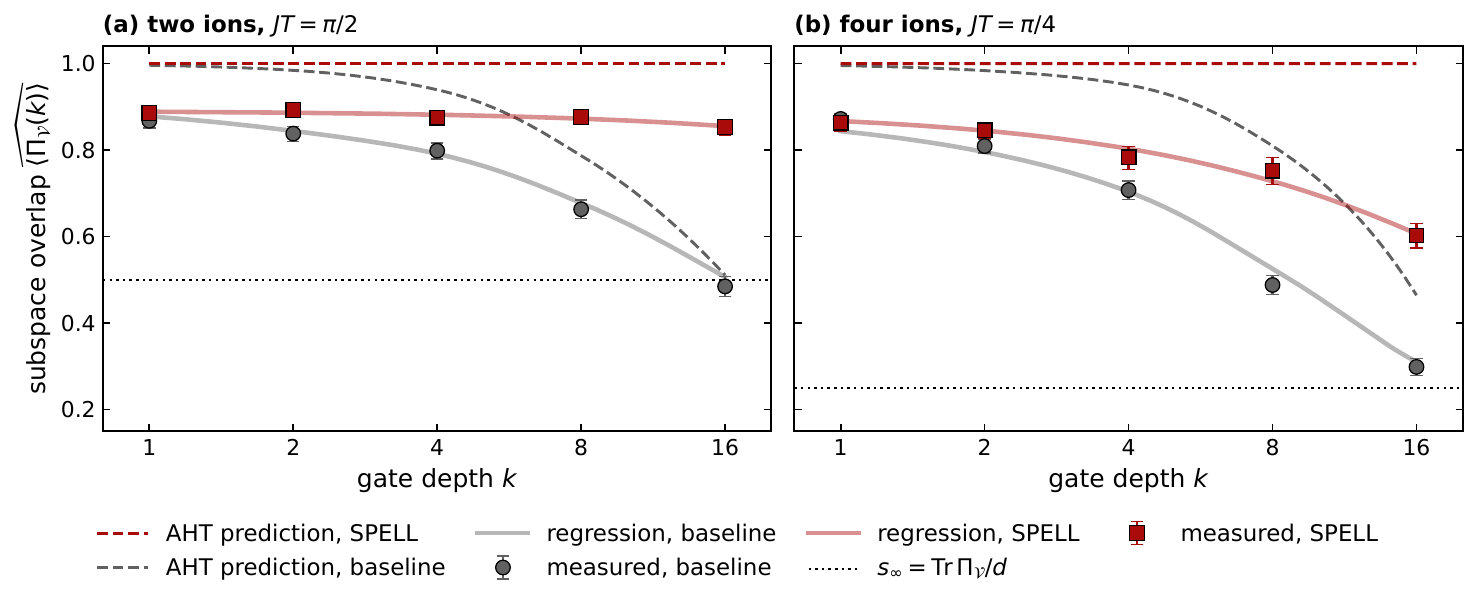}
	\caption{\textbf{Leakage suppression via \Ac{SPELL}.}
	Estimated subspace overlap $\widehat{\langle\Pi_{\mathcal V}(k)\rangle}$ (see \cref{eq:subspace}) against gate depth $k$, for (a) a two-ion and (b) a four-ion register at the indicated gate times.
	Grey: baseline without \ac{SPELL}; red: with \ac{SPELL}.
    Markers are measured values, dashed lines are the parameter-free zeroth-order \ac{AHT} predictions for the coherent dynamics alone, interpolated between the discrete depths; pale solid lines are the regression of \cref{eq:ovlp_fit}, which adds a depolarizing decay. Dotted lines mark the fully depolarized value $s_\infty=\Tr\Pi_{\mathcal V}/d$. Fit parameters are listed in \cref{tab:overlap_fit_results}.}
	\label{fig:rpe_subspace}
\end{figure*}
\begin{table}[!tbp]
	\centering
	\begin{tabular}{lccccc}
		\toprule
		Data
    & $n_s$
		& $s_0$
		& $s_\infty$
		& $a$
		& $\chi^2_{\rm red}$\\
		\midrule
		$n_q = 2$, base
    & $\approx$ 900
		& $0.88(2)$
		& $0.5$ (fixed)
		& $0.035(17)$
		& $0.36$\\
		
		$n_q = 2$, SPELL
    & $\approx$ 700
		& $0.89(1)$
		& $0.5$ (fixed)
		& $0.006(4)$
		& $0.14$\\
		
		$n_q = 4$, base
    & $\approx$ 1000
		& $0.89$ (fixed)
		& $0.25$ (fixed)
		& $0.070(6)$
		& $2.1$ \\
		
		$n_q = 4$, SPELL
    & $\approx$ 600
		& $0.89$ (fixed)
		& $0.25$ (fixed)
		& $0.037(4)$
		& $0.32$ \\
		\bottomrule
	\end{tabular}
	\caption{Fit results for the measured overlap with ansatz $s(k)$ in \cref{eq:ovlp_fit} for independent \ac{RPE} experiments with and without (base) \ac{SPELL}, respectively, on $n_q = 2$ and $n_q=4$ qubits. Parentheses indicate the $1\sigma$ uncertainty in the final digits. The \ac{SPAM} constant, $s_0$, was measured for $n_q=4$ and hence kept fixed during regression. $s_{\infty}$ corresponds to the overlap after the system undergoes depolarization to the noise floor, whereas the parameter $a$ corresponds to the decay rate of the assumed effective depolarization channel in \cref{eq:channel}. The column $n_s$ indicates the approximate number of retained shots per gate depth and measurement setting; the actual shot counts vary with depth.}
	\label{tab:overlap_fit_results}
\end{table}

\FloatBarrier
\section{Conclusion} \label{sec:conclusion}
We have demonstrated a complete diagnosis--repair--validation cycle
using compressive \ac{GST} to characterize eleQtron's
\ac{DD}-based entangling gate. Our analysis of the effective \ac{MAGIC} Hamiltonian
during finite-duration pulses identifies a renormalization of the
coupling and parasitic transverse interactions. A gate-time correction
compensates the former, while \ac{SPELL} suppresses the latter by conjugating
decoupling blocks with virtual-$Z$ layers, without additional gate time
or pulse-area errors. We validate these corrections using two-qubit mGST
and demonstrate their practical benefit for \ac{RPE} on two- and
four-qubit registers.

Future work could explore time-symmetrized Hadamard layers that traverse
the columns of the sign matrix $S$ (\cref{eq:S_4qb}) in forward
and reverse order. Such constructions could suppress higher-order
Magnus terms, provided the full toggling-frame Hamiltonian satisfies
the required time symmetry. Alternative decoupling constructions could
reduce the number of required blocks. Finally, combining \ac{SPELL} with
the filter-function formalism~\cite{green2013,biercuk2011} could enable
joint optimization of finite-pulse error suppression and protection
against environmental noise.

\section{Acknowledgements}
We thank Raphael Brieger for advice on mGST and Alexander Gresch for contributions to its extension. We also thank Alejandro Bermudez for a thorough review of the manuscript, Georg Enzian for contributions to the initial investigation of the gate-time correction, Farhan Manegar for designing the Ruby machine figure, Pedram Yaghoubi for contributions to the cooling protocols, and Patrick Barthel for maintaining the experimental setup. We are grateful to Patrick H. Huber and Markus Nünnerich for many insightful discussions on mGST and SPELL, and for highlighting the applicability of SPELL to resonant entangling gates~\cite{Nuenn2027}.

Rohling and Kliesch received funding from 
the Deutsche Forschungsgemeinschaft (DFG, German Research Foundation) within the Emmy Noether program (grant number 441423094);
as part of the TouQan project within the QuantERA~II Programme that has received funding from the EU's H2020 research and innovation programme under Grant Agreement No.\ 101017733,
and from the Deutsche Forschungsgemeinschaft (DFG, German Research Foundation) under the grant number 532779266;
by the German Federal Ministry of Research, Technology and Space (BMFTR) within the funding program ``quantum technologies -- from basic research to market'' via the joint projects
MIQRO (grant number 13N15522); 
and by the Fujitsu Germany GmbH as part of the endowed professorship ``Quantum Inspired and Quantum Optimization.''
The work done by EleQtron GmbH is based on a project that was funded by the German Federal Ministry for Education and Research under the funding reference number 13N16437.
The work of EleQtron GmbH was also funded by the European Union (MAGICAL, Grant Agreement No. 101218305). Views and opinions expressed are, however, those of the authors only and do not necessarily reflect those of the European Union or the European Innovation Council and SMEs Executive Agency (EISMEA). Neither the European Union nor the granting authority can be held responsible for them.

\section{AI statement}
Parts of this manuscript were drafted and edited with the assistance of Claude (Anthropic), primarily the model Claude Fable~5, Claude Opus~5 and OpenAI’s ChatGPT (GPT-6).
The assistance comprised literature search and reference verification, LaTeX maintenance, drafting of text passages, and an independent numerical verification of the results of \cref{app:AHT,app:couplings} at 50-digit precision.
AI-drafted text was reviewed and revised by the authors.
The authors take full responsibility for all scientific claims, derivations, and experimental results.


\begin{acronym}[POVM]
\acro{AC}{acronym}
\acro{AHT}{average Hamiltonian theory} 
\acro{AGF}{average gate fidelity}

\acro{BOG}{binned outcome generation}

\acro{CP}{completely positive}
\acro{CPT}{completely positive and trace preserving}
\acro{CZ}{controlled-$Z$} 
\acro{CS}{compressed sensing} 

\acro{DD}{dynamical decoupling}
\acro{DFE}{direct fidelity estimation} 
\acro{DM}{dark matter}

\acro{GST}{gate set tomography}
\acro{GUE}{Gaussian unitary ensemble}

\acro{HOG}{heavy outcome generation}

\acro{MAGIC}{magnetic gradient-induced coupling} 
\acro{MBL}{many-body localization}
\acro{ML}{machine learning}
\acro{MLE}{maximum likelihood estimation}
\acro{MPO}{matrix product operator}
\acro{MPS}{matrix product state}
\acro{MUBs}{mutually unbiased bases} 
\acro{MW}{micro wave}
\acro{NMR}{nuclear magnetic resonance} 

\acro{PTM}{Pauli transfer matrix} 

\acro{NISQ}{noisy and intermediate scale quantum}

\acro{POVM}{positive operator-valued measure}
\acro{PVM}{projector-valued measure}

\acro{QAOA}{quantum approximate optimization algorithm}
\acro{QPU}{quantum processing unit} 
\acro{QML}{quantum machine learning}
\acro{QMT}{measurement tomography}
\acro{QPT}{quantum process tomography}

\acro{RDM}{reduced density matrix}
\acro{RPE}{robust phase estimation} 

\acro{SDP}{semidefinite program}
\acro{SFE}{shadow fidelity estimation}
\acro{SIC}{symmetric, informationally complete}
\acro{SPAM}{state preparation and measurement}
\acro{SPELL}{Sign-Patterned Exchange-ELiminating Layer}

\acro{RB}{randomized benchmarking}
\acro{rf}{radio frequency}

\acro{TT}{tensor train}
\acro{TV}{total variation}
\acro{UR}{universally robust} 

\acro{VQA}{variational quantum algorithm}

\acro{VQE}{variational quantum eigensolver}

\acro{XEB}{cross-entropy benchmarking}

\end{acronym}

\phantomsection
\addcontentsline{toc}{section}{References}
\bibliographystyle{myapsrev4-2}
\bibliography{my_bib}

\appendix
\crefalias{section}{appendix} 
\crefalias{subsection}{appendix} 

\phantomsection
\addcontentsline{toc}{section}{Appendix}
\section*{Appendix} 

\counterwithin{equation}{section} 

\section{Single-qubit benchmark of the mGST reconstruction}
\label{app:1Q}
%
In this section we depict the results of 1-qubit mGST. We demonstrate that
injected noise is characterized as expected.

\begin{figure*}[!tbp]
	\centering
	\includegraphics[width=\linewidth]{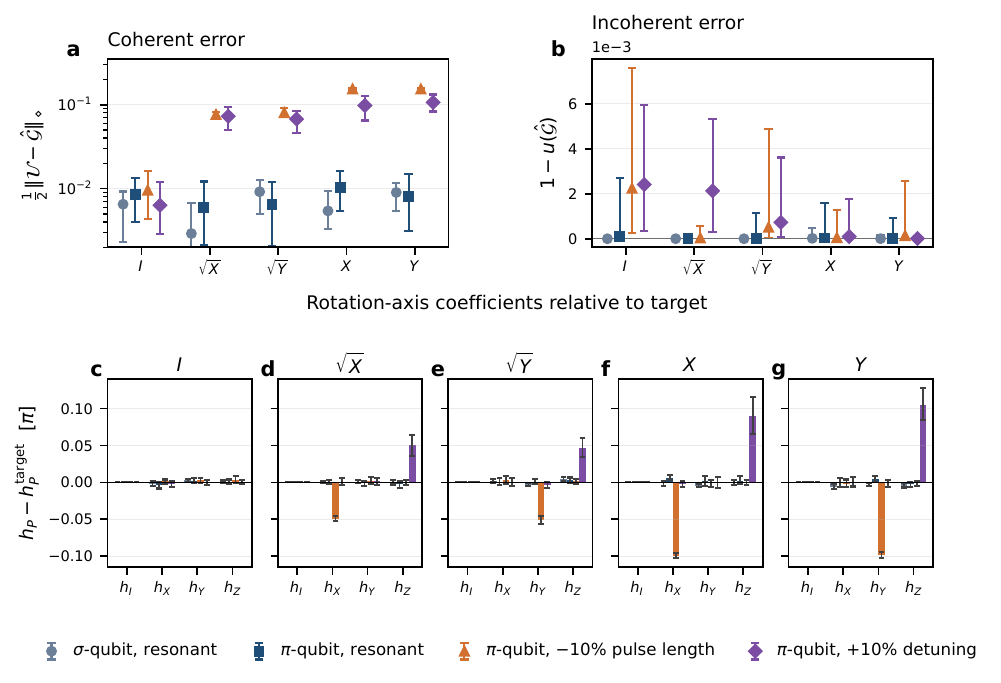}
	\caption{\textbf{mGST resolves injected single-qubit miscalibrations.}
(a) Diamond distance to the target (logarithmic scale).
(b) Non-unitarity $1-u$, in units of $10^{-3}$.
(c)--(g) Deviations of the dimensionless rotation-axis coefficients,
$h_P-h_P^{\mathrm{target}}$, for all five gates of the set, from the Kraus-rank-1 reconstructions.
Resonant $\sigma$- and $\pi$-qubit measurements serve as references.
A $-10\%$ pulse-length error reduces the on-axis coefficients as
predicted, while a detuning of $\Delta/\Omega=0.1$ produces
$h_Z\approx0.05$ for $\sqrt{X},\sqrt{Y}$ and $h_Z\approx0.10$ for $X,Y$.
The detuning reconstruction uses fixed \ac{POVM} elements estimated
from a detection-calibration confusion matrix obtained using composite
pulses. Markers denote bootstrap medians and error bars indicate
$95\%$ bootstrap intervals; per-gate diamond distances and non-unitarities with their intervals are given in \cref{fig:heat_1Q}.}
	\label{fig:mGST_1Q_summary}
\end{figure*}

To validate the diagnostic capabilities of our mGST framework, we performed a
series of 1-qubit experiments, the results of which are illustrated in
\cref{fig:mGST_1Q_summary}. The gate set evaluated consists of the Identity
($I$), $\sqrt{X}$, $\sqrt{Y}$, $X$, and $Y$ gates. We established a baseline of
the gate performance and subsequently injected specific, known errors, namely, a
pulse-length error and a detuning error, to verify whether mGST could accurately
identify and quantify them.

\begin{figure*}[!tbp]
	\centering
	\includegraphics[width=0.92\linewidth]{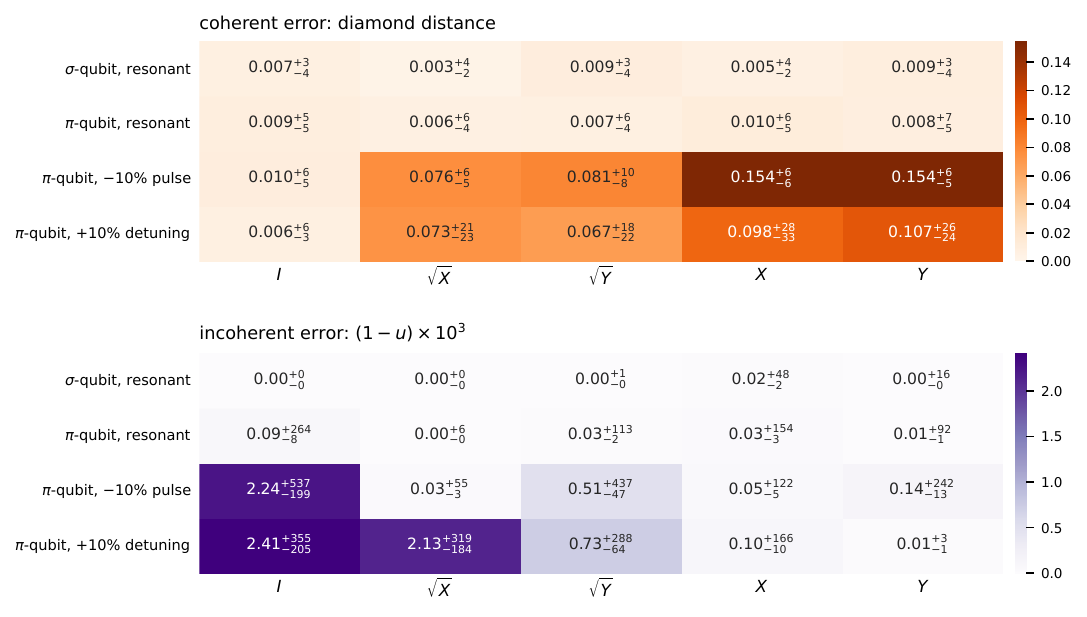}
	\caption{Gate-quality measures of the single-qubit reconstructions, for the four data sets of \cref{fig:mGST_1Q_summary} and the five gates of the set. Top: diamond distance to the target. Bottom: non-unitarity, in units of $10^{-3}$. Entries are bootstrap medians over $220$ resamples; the corresponding $95\%$ intervals are listed in the tables below.}
	\label{fig:heat_1Q}
\end{figure*}

\paragraph{Baseline Measurement}
Under standard, on-resonance driving conditions, the mGST reconstruction reports
high gate quality for the non-magnetic-field-sensitive and
magnetic-field-sensitive qubit (grey-blue and dark blue, respectively, in
\cref{fig:mGST_1Q_summary}). The diamond distances for all gates remain on the
order of $10^{-2}$, maintaining a high unitarity of $> 0.9995$, see details in
\cref{fig:heat_1Q}. The
reconstructed rotation axis coefficients in the unit of $\pi$ tightly match the
ideal target values; for instance, $h_X \approx 1.006(4)$ and $0.996(4)$ for the $X$
gate and $h_X \approx 0.501(3)$ and $0.502(2)$ for the $\sqrt{X}$ gate; the details
are provided in \cref{fig:mGST_1Q_summary} in the
Appendix.

\paragraph{Pulse-Length Error}
We deliberately shortened the pulse duration to $0.90$ of its calibrated time,
physically corresponding to a $-10\%$ under-rotation, see the orange symbols in
\cref{fig:mGST_1Q_summary}. The mGST reconstruction recovers this deviation quantitatively. 
The rotation angle parameters scale accordingly: the
$h_X$ coefficient for the $X$ gate is estimated at $0.901_{-4}^{+4}$ (compared to the
expected value of $0.90$
), and
the $\sqrt{X}$ gate yields $h_X = 0.451_{-3}^{+3}$ (expected $0.45$). 
Similarly, the $Y$ and
$\sqrt{Y}$ gates exhibit proportional reductions in their $h_Y$ coefficients. As
expected, the diamond distance correspondingly increases, being at
$\approx 0.08$ for the $\sqrt{X}$ and $\sqrt{Y}$ gates and 
$\approx 0.154$ for the $X$ and $Y$ gates. These errors are within the prediction of 
$\approx 0.078$ and $\approx 0.156$.

\paragraph{Detuning Error}
Finally, we introduced a detuning of $\delta = \Delta/\Omega = 0.1$ (see the
purple symbols in \cref{fig:mGST_1Q_summary}). To resolve this error, we
performed compressive \ac{GST} with fixed \ac{POVM} elements, estimated from the
confusion matrix obtained in a detection calibration using composite
pulses.\footnote{The mGST implementation \cite{mGSTgit} supports holding supplied
state-preparation and measurement estimates fixed during gate reconstruction
through its \texttt{fixed elements} option~\cite{brieger2024thesis}.}

Detuning tilts the rotation axis towards $Z$, producing a non-zero
coefficient $h_Z$. With the measurement operators fixed, the
reconstruction resolves this signature:
$h_Z=0.051_{-14}^{+15}$ and $0.046_{-14}^{+12}$ for $\sqrt{X}$ and
$\sqrt{Y}$, respectively, and $0.090_{-26}^{+24}$ and
$0.105_{-23}^{+20}$ for $X$ and $Y$.
These values agree with the predicted coefficients of $0.05$ and
$0.10$ within the reported intervals for $\delta = 0.1$, demonstrating that this
calibration-assisted reconstruction identifies both the magnitude
and operator content of the injected error.
For the gate quality measure, the diamond distance shows $0.073_{-23}^{+21}$ 
and $0.066_{-20}^{+19}$ for $\sqrt{X}$ and
$\sqrt{Y}$, respectively, and $0.098_{-33}^{+28}$ and
$0.106_{-23}^{+27}$ for $X$ and $Y$. These errors for $\delta = 0.1$ are within 
the prediction of $\approx 0.07$ and $\approx 0.10$.

\FloatBarrier

\section{Diamond distance of rotation miscalibrations}
\label{app:errmeasures}

In this appendix, we briefly derive the closed-form diamond norm expressions for over- and under-rotation errors and detuning errors from \cref{subsec:mGST_overview}, which we used to interpret the single-qubit reconstructions of \cref{app:1Q}. 

\subsection{Over- and under-rotation}
We will use the following notation. 
For a set $S$ we denote by $\conv(S)$ its convex hull and by $\dist(x,S)$ the Euclidean distance between a point $x$ and $S$. 
For an operator $X$ we denote by $\spec(X)$ the set of its eigenvalues. 
The superoperator given by the conjugation with $X$ is denoted in calligraphic by $\mathcal X\coloneqq X^\dagger(\argdot) X$. 
$\vec \sigma \coloneqq (X,Y,Z)$ denotes the vector of Pauli matrices. 

In terms of this notation, the diamond distance between two unitaries $U,V$ is given by (see, e.g., Ref.~\cite{kliesch2021}) 
\begin{equation}\label{eq:diamond_dist_of_unitaries}
\frac{1}{2}\norm{\mathcal U-\mathcal V}_\diamond
=
\sqrt{ 1 - \dist\left( 0, \conv \spec(U^\dagger V) \right)^2 }. 
\end{equation}

A standard rotation and over/under-rotation are given by
\begin{equation}
  U \coloneqq 
  \e^{-\i\frac{\theta}{2}\hat{n}\cdot\vec{\sigma}},
  \qquad
  V\coloneqq 
  \e^{-\i\frac{\theta+\delta}{2}\hat{n}\cdot\vec{\sigma}}.
\end{equation}
Therefore, $U^\dagger V = \e^{-\i\frac{\delta}{2}\hat{n}\cdot\vec{\sigma}}$ and the corresponding eigenvalues are $\lambda_\pm = \e^{\pm \i \delta}$. Hence, we obtain
$\dist\bigl( 0,\conv(\{\lambda_+,\lambda_-\}) \bigr)
=
\abs{\cos\frac{\delta}{2}}$, 
and thus
\begin{equation}
    \frac{1}{2} \norm*{\mathcal U- \mathcal V}_\diamond 
    = 
    \abs*{\sin\frac{\delta}{2}}. 
\end{equation}

\subsection{Detuning}
In the rotating frame, the realized Hamiltonian is given by
\begin{align}
  H &= \frac{\Omega}{2}\,X + \frac{\Delta}{2}\,Z,
\end{align}
where $\Omega$ is the Rabi frequency and $\Delta$ the detuning.
We define $\delta \equiv \frac{\Delta}{\Omega},
  t = \frac{\theta}{\Omega}$, where $\theta$ is the angle of rotation. The unitaries of the ideal and detuned rotation are given by 
\begin{equation}
\begin{aligned}
  U &= \exp\!\Big(-\i\,\tfrac{\theta}{2}\,\sigma_x\Big) ,
  \label{eq:ideal}\\[4pt]
  V &= \exp\!\Big(-\i\,\tfrac{\theta'}{2}\,\hat{n}\cdot\vec{\sigma}\Big) ,
  \qquad
  \theta' = \theta\sqrt{1+\delta^{2}} ,
  \qquad
  \hat{n} = \frac{(1,0,\delta)}{\sqrt{1+\delta^{2}}} .
\end{aligned}
\end{equation}

Then, as $U^\dagger V\in\mathrm{SU}(2)$ its eigenvalues are of the form 
\begin{equation}
  \lambda_\pm = \e^{\pm\i\varphi} 
\end{equation}
for some $\varphi$ and $\tfrac{1}{2}\Tr(U^{\dagger}V) = \frac12 (\lambda_+ + \lambda_-)$. 
With $c \coloneqq \cos(\theta/2), s\coloneqq \sin(\theta/2), c' \coloneqq \cos(\theta'/2), s'\coloneqq \sin(\theta'/2)$ we have $U^\dagger = c\1 + \i s X$ and $V = c'\1 - \i s' \hat n\cdot \vec \sigma$.
So, 
\begin{equation}
\begin{aligned}
U^\dagger V 
&= 
cc'\1 -\i cs' \hat n\cdot \vec \sigma +\i sc' X + ss'X(\hat n\cdot \vec \sigma)
\\
&= 
cc'\1 -\i cs' \hat n\cdot \vec \sigma +\i sc' X + 
  ss'\left(n_x\1 + \i e_x \times \hat n \cdot \vec \sigma \right)
\end{aligned}
\end{equation}
with $e_x = (1,0,0)$. 
Together, 
\begin{equation}
\begin{aligned}
  \dist(0,\conv \spec(U^\dagger V)) 
  &= \frac 12 \Tr[U^\dagger V ]
  \\
  &= cc' + ss' n_x 
  \\
  &= \cos \frac{\theta}{2} \cos \frac{\theta'}{2} 
    + 
    \frac{1}{\sqrt{1+\delta^2}} \sin \frac{\theta}{2} \sin \frac{\theta'}{2}, 
\end{aligned}
\end{equation}
and with \cref{eq:diamond_dist_of_unitaries} the diamond distance is 
\begin{equation}
  \frac{1}{2}\norm[\big]{\Phi_{U}-\Phi_{V}}_{\diamond}
  = 
  \sqrt{1-r^{2}}.
\end{equation}
It can be approximated as
\begin{equation}
  \frac{1}{2}\norm[\big]{\Phi_{U}-\Phi_{V}}_{\diamond}
  =
  \abs*{\delta \sin\frac{\theta}{2}} 
  +\LandauO(\delta^3)
\end{equation}
whenever $\abs{\sin(\theta/2)}\geq c$ for some constant $c>0$ (otherwise the approximation error is $\LandauO(\delta^2)$). 

\FloatBarrier
\section{Simple derivation for the effective Hamiltonian}
\label{app:AHT}
We give a detailled derivation of the effective Hamiltonian in 0th-order AHT.

\subsection{System and control Hamiltonian} \label{sec:effective_Hamiltonian}
Consider an $n$-qubit system interacting via the (effective) Hamiltonian of \cref{eq:HZZ}
\begin{equation}
    \Hzz = \frac{1}{2}\sum_{i<j} J_{ij} Z_i Z_j .
\end{equation}
A $\UR{N}$ sequence consists of free-evolution intervals and global finite-width pulses. During a rectangular pulse $k$ of duration $\epsilon$ and phase $\phi_k$, we use the convention
\begin{equation}
    \Hc^{(k)} = \frac{\Omega}{2}
    \sum_{q=1}^n
    \left(\cos\phi_k\,X_q + \sin\phi_k\,Y_q\right),
    \qquad
    \Omega\epsilon = \pi .
\end{equation}
Hence
\begin{equation}
    \Omega = \frac{\pi}{\epsilon},
    \qquad
    \Hc^{(k)} = \frac{\pi}{2\epsilon}
    \sum_{q=1}^n
    \left(\cos\phi_k\,X_q + \sin\phi_k\,Y_q\right).
\end{equation}
During a pulse, the Hamiltonian in the lab frame is given by
\begin{equation}
    H^{(k)}
    = \Hzz + \Hc^{(k)} .
\end{equation}
During a free interval, it is simply
\begin{equation}
    H^{(k)} = \Hzz .
\end{equation}

\subsection{Exact interval propagators}
If the Hamiltonian is constant on an interval $I_k=[t_{k-1},t_k]$, then the interval time evolution operator is
\begin{equation}
    U_k
    = \exp\left[-\i  H_k (t_k-t_{k-1})\right].
\end{equation}
The full sequence propagator is the time-ordered product
\begin{equation}
    U(T)
    = U_M U_{M-1}\cdots U_2 U_1 
\end{equation}
or, equivalently, 
\begin{equation}
    U(T)
    = \Tord\exp\left[-\i \int_0^T H(t)\,dt\right].
\end{equation}

\subsection{Control-frame transformation during a pulse}
For one rectangular pulse, the control Hamiltonian $\Hc^{(k)}$ is constant. We hence have
\begin{equation}
    \Uc^{(k)}(u)
    = \exp\left[-\i u\Hc^{(k)}\right],
    \qquad 0\le u\le \epsilon .
\end{equation}
To separate the strong control from the interaction, we switch to the interaction picture (during a pulsed interval)
\begin{equation}
    U_{\mathrm{pulse}}^{(k)}(u)
    = \Uc^{(k)}(u)\,\UI^{(k)}(u).
\end{equation}
Then the interaction-picture  time evolution operator satisfies
\begin{equation}
    \i\frac{d}{du}\UI^{(k)}(u)
    = \widetilde H^{(k)}(u)\,\UI^{(k)}(u),
\end{equation}
where
\begin{equation}
    \widetilde H^{(k)}(u)
    = \Uc^{(k)\dagger}(u)\,\Hzz\,\Uc^{(k)}(u) .
\end{equation}
Formally we write
\begin{equation}
    \UI^{(k)}(\epsilon)
    = \Tord\exp\left[-\i \int_0^\epsilon
    \widetilde H^{(k)}(u)\,du\right] ,
\end{equation}
in other words
\begin{equation}
    \exp\left[-\i \epsilon(\Hzz+\Hc^{(k)})\right]
    = \exp\left[-\i \epsilon\Hc^{(k)}\right]
    \Tord\exp\left[-\i \int_0^\epsilon
    \Uc^{(k)\dagger}(u)\Hzz\Uc^{(k)}(u)\,du\right].
\end{equation}

\subsection{Non-zero width pulse toggling-frame Hamiltonian}
For a single qubit, we can define
\begin{equation}
    \sigma_\phi = \cos\phi\,X + \sin\phi\,Y,
    \qquad
    \Uc(u) = \exp\left[-\i \frac{\theta(u)}{2}\sigma_\phi\right],
    \qquad
    \theta(u)=\Omega u=\frac{\pi u}{\epsilon} .
\end{equation}
With this convention,
\begin{equation}
    \Uc^\dagger(u) Z_q \Uc(u)
    = \cos\theta\,Z_q
    + \sin\theta\left(\cos\phi\,Y_q-\sin\phi\,X_q\right) .
\end{equation}
Setting
\begin{equation}
    c = \cos{(\theta(u))},
    \qquad
    s = \sin{(\theta(u))},
\end{equation}
then during a global pulse of phase $\phi$,
\begin{align}
    \widetilde H(u)
    & = \frac{1}{2}\sum_{i<j} J_{ij}
    \left[cZ_i+s\left(\cos\phi\,Y_i-\sin\phi\,X_i\right)\right]
    \left[cZ_j+s\left(\cos\phi\,Y_j-\sin\phi\,X_j\right)\right] .
\end{align}
For an $X$ pulse, $\phi=0$, this becomes
\begin{equation}
    \widetilde H_{X\text{-pulse}}(u)
    =\frac{1}{2} \sum_{i<j} J_{ij}
    \left[c^2 Z_iZ_j + cs(Z_iY_j+Y_iZ_j)+s^2Y_iY_j\right].
    \label{x-pulse}
\end{equation}
For a $Y$ pulse, $\phi=\pi/2$, this becomes
\begin{equation}
    \widetilde H_{Y\text{-pulse}}(u)
    =\frac{1}{2} \sum_{i<j} J_{ij}
    \left[c^2 Z_iZ_j - cs(Z_iX_j+X_iZ_j)+s^2X_iX_j\right].
        \label{y-pulse}
\end{equation}

\subsection{Toggling-frame Hamiltonian for entire UR-sequence}
The previous subsection describes one pulse in its local pulse frame. For the full $\UR{N}$ sequence, one must also include the cumulative pulses \emph{before} the current interval.
Let $g_{k-1}$ denote the cumulative control propagator before pulse $k$, i.e.\ 
\begin{equation}
g_{k-1} = U_c^{(k-1)}(\epsilon)\cdots U_c^{(1)}(\epsilon)\,.
\label{cumulative_control}
\end{equation}
During a free interval after previous pulses, the toggling-frame Hamiltonian is given by
\begin{equation}
    \widetilde H_{\mathrm{free}}^{(k)}
    = g_{k-1}^\dagger \Hzz g_{k-1} .
    \label{free_ham_I}
\end{equation}
During pulse $k$, with local pulse time $u\in[0,\epsilon]$, we have instead
\begin{equation}
    \widetilde H_{\mathrm{pulse}}^{(k)}(u)
    = g_{k-1}^\dagger
      \Uc^{(k)\dagger}(u)\,
      \Hzz\,
      \Uc^{(k)}(u)
      g_{k-1} .
      \label{pulse_ham_I}
\end{equation}
Thus the full sequence is described by one piecewise-defined toggling-frame Hamiltonian $\widetilde H(t)$, given by \cref{free_ham_I,pulse_ham_I}.

\subsection{Average Hamiltonian for a UR-sequence}
In the toggling frame, the residual time evolution operator is written using the Magnus expansion~\cite{magnus1954,blanes2009},
\begin{equation}
    U_I(T)
    = \exp(\Omega_1+\Omega_2+\Omega_3+\cdots),
\end{equation}
with
\begin{equation}
    -\i\overline H T = \Omega_1+\Omega_2+\Omega_3+\cdots .
\end{equation}
In the common \ac{AHT} convention,
\begin{equation}
    \overline H
    = \overline H^{(0)}+\overline H^{(1)}+\overline H^{(2)}+\cdots .
\end{equation}
The zeroth-order term is
\begin{equation}
    \overline H^{(0)}
    = \frac{1}{T}\int_0^T \widetilde H(t)\,dt .
   \label{0th_order}
\end{equation}
Because the integral is linear, this can be evaluated interval by interval:
\begin{equation}
    \overline H^{(0)}
    = \frac{1}{T}\sum_k \int_{I_k}\widetilde H_k(t)\,dt .
\end{equation}
The first correction is
\begin{equation}
    \overline H^{(1)}
    = -\frac{\i}{2T}
    \int_0^T dt_2\int_0^{t_2}dt_1\,
    [\widetilde H(t_2),\widetilde H(t_1)] .
\end{equation}
The double integral contains commutators between Hamiltonians belonging to different intervals. It should be noted that we take the \ac{UR}-sequences to be cyclic, i.e.\ the phases are chosen s.t.\ the net control after the whole sequence $g_N = \exp(\i\xi)\,\mathbb I $ in \cref{cumulative_control}. We hence have $U_{\mathrm{lab}}(T)\sim U_I(T)$.

\subsection{Global X/Y UR pulses and the zeroth-order finite-width contribution}
Now we work to $0$th order in \ac{AHT} and compute  $\overline H^{(0)}$ from \cref{0th_order} for a global \ac{UR} sequence acting identically on all qubits. Since every completed $\pi$ pulse about an axis in the $xy$ plane maps
\begin{equation}
    Z_q \mapsto -Z_q,
\end{equation}
one obtains
\begin{equation}
    g_{k-1}^\dagger Z_q g_{k-1}=\eta_{k-1}Z_q,
    \qquad \eta_{k-1}=\pm 1 .
\end{equation}
Hence every two-body $ZZ$ term is invariant:
\begin{equation}
    g_{k-1}^\dagger Z_iZ_j g_{k-1}
    = (\eta_{k-1}Z_i)(\eta_{k-1}Z_j)
    = Z_iZ_j .
\end{equation}
Therefore
\begin{equation}
    g_{k-1}^\dagger \Hzz g_{k-1}=\Hzz .
\end{equation}
This proves that the free intervals contribute simply
\begin{equation}
    \Omega_{1,\mathrm{free}}
    = -\i\,N\tau\,\Hzz
\end{equation}
for a sequence with total free-evolution time $N\tau$. During a finite-width pulse, however, the sign-flip argument applies only at the end of the completed pulse. During the pulse, the rotation angle is
\begin{equation}
    \theta(u)=\frac{\pi u}{\epsilon},
    \qquad 0\leq u\leq \epsilon .
\end{equation}
Thus the operator $Z_q$ is continuously rotated by transverse Pauli operators, c.f.\ \cref{x-pulse,y-pulse}. For an $X$ pulse,
\begin{equation}
    U_X^\dagger(u)Z_qU_X(u)
    = \cos{(\theta(u))}\,Z_q+\sin{(\theta(u))}\,Y_q,
\end{equation}
and therefore
\begin{align}
    U_X^\dagger(u)Z_iZ_jU_X(u)
    =\cos^2\theta\,Z_iZ_j
    +\cos\theta\sin\theta\,(Z_iY_j+Y_iZ_j)
    +\sin^2\theta\,Y_iY_j .
\end{align}
For a $Y$ pulse,
\begin{equation}
    U_Y^\dagger(u)Z_qU_Y(u)
    = \cos\theta\,Z_q-\sin\theta\,X_q,
\end{equation}
and hence
\begin{align}
    U_Y^\dagger(u)Z_iZ_jU_Y(u)
    =\cos^2\theta\,Z_iZ_j
    -\cos\theta\sin\theta\,(Z_iX_j+X_iZ_j)
    +\sin^2\theta\,X_iX_j .
\end{align}
For a rectangular $\pi$ pulse,
\begin{equation}
    \int_0^\epsilon \cos\theta(u)\sin\theta(u)\,du=0,
\end{equation}
while
\begin{equation}
    \int_0^\epsilon \cos^2\theta(u)\,du
    =
    \int_0^\epsilon \sin^2\theta(u)\,du
    =\frac{\epsilon}{2} .
\end{equation}
Therefore a finite $X$ pulse contributes
\begin{equation}
    \int_0^\epsilon U_X^\dagger(u)\Hzz U_X(u)\,du
    = \frac{\epsilon}{4}\sum_{i<j}J_{ij}
    \left(Z_iZ_j+Y_iY_j\right),
\end{equation}
whereas a finite $Y$ pulse contributes
\begin{equation}
    \int_0^\epsilon U_Y^\dagger(u)\Hzz U_Y(u)\,du
    = \frac{\epsilon}{4}\sum_{i<j}J_{ij}
    \left(Z_iZ_j+X_iX_j\right).
\end{equation}
We still have to perform the conjugation with the cumulative pulses, c.f.\ \cref{pulse_ham_I}. For the sake of simplicity,  we can restrict ourselves to a choice of phases, s.t. each pulse of our \ac{UR}-sequence corresponds to a $\pi$-pulse around $\pm X$ or $\pm Y$. The signs of $\pm X$ or $\pm Y$ axes do not affect these surviving zeroth-order transverse terms; they only change the mixed $ZX/XZ$ or $ZY/YZ$ terms, which integrate to zero for a complete rectangular $\pi$ pulse.

More generally, let $n_X$ be the number of finite pulses whose effective toggling-frame axis is $\pm X$, and let $n_Y$ be the number whose effective toggling-frame axis is $\pm Y$, with
\begin{equation}
    n_X+n_Y=N .
\end{equation}
Then the total first Magnus term is
\begin{equation}
    \Omega_1
    = -\frac{\i}{2}\sum_{i<j}J_{ij}
    \left[
    \left(N\tau+\frac{N\epsilon}{2}\right)Z_iZ_j
    +\frac{n_Y\epsilon}{2}X_iX_j
    +\frac{n_X\epsilon}{2}Y_iY_j
    \right].
\end{equation}
With
\begin{equation}
    T=N(\tau+\epsilon),
\end{equation}
the zeroth-order average Hamiltonian is
\begin{equation}
    \overline H^{(0)}
    =\frac{1}{2} \sum_{i<j}J_{ij}
    \left[
    \frac{\tau+\epsilon/2}{\tau+\epsilon}Z_iZ_j
    +\frac{n_Y}{N}\frac{\epsilon}{2(\tau+\epsilon)}X_iX_j
    +\frac{n_X}{N}\frac{\epsilon}{2(\tau+\epsilon)}Y_iY_j
    \right].
    \label{eq:AHT_0th_order}
\end{equation}
For a $\UR{8}$ sequence with equal numbers of $\pm X$ and $\pm Y$ pulses,
\begin{equation}
    n_X=n_Y=4,
\end{equation}
and therefore
\begin{equation}
    \overline H^{(0)}
    =\frac{1}{2} \sum_{i<j}J_{ij}
    \left[
    \frac{\tau+\epsilon/2}{\tau+\epsilon}Z_iZ_j
    +\frac{\epsilon}{4(\tau+\epsilon)}
    \left(X_iX_j+Y_iY_j\right)
    \right].
\end{equation}

\section{Effective couplings of a \texorpdfstring{$\UR{N}$}{UR(N)} sequence for two qubits}
\label{app:couplings}
\subsection{Model and conventions}
\label{app:conventions}
We take the register Hamiltonian $H_{ZZ}=J\,Z^{(1)}Z^{(2)}/2$ to be
static throughout. The interaction is also active during each pulse. Throughout
this appendix $X,Y,Z$ denote the single-qubit Pauli operators, superscripts label
the qubit, and $P_\mu$ with $\mu\in\{I,x,y,z\}$ denotes the Pauli basis
$P_I=I$, $P_x=X$, $P_y=Y$, $P_z=Z$; where no confusion arises we
abbreviate $P_\mu^{(1)}P_\nu^{(2)}$ by juxtaposition, e.g.\
$ZZ\equiv Z^{(1)}Z^{(2)}$. We write the propagator of one pulse block
symmetrically about the pulse,
\begin{equation}
  U_k \;=\; U_{ZZ}(\phi_f/2)\; U_p(\phi_k)\; U_{ZZ}(\phi_f/2),
  \qquad
  U_{ZZ}(\phi) = \e^{-\i\phi\, Z^{(1)}Z^{(2)}/2},
  \label{eq:app-block}
\end{equation}
where $U_p(\phi_k)$ is a $\pi$ pulse about the axis
$\cos\phi_k\,\hat{x}+\sin\phi_k\,\hat{y}$ applied to both qubits, generated by
\begin{equation}
  H_p(\phi_k) \;=\;
  \frac{\Omega}{2}\sum_{q=1,2}
    \big(\cos\phi_k\,X^{(q)}+\sin\phi_k\,Y^{(q)}\big)
  \;+\; \frac{J}{2}\,Z^{(1)}Z^{(2)},
  \label{eq:app-pulseham}
\end{equation}
so that a $\pi$ pulse occupies $\epsilon=\pi/\Omega$, and $\phi_f=J\tau$ is the phase
accumulated on the free interval of duration $\tau$ between pulses. The sign of
the $\hat y$ component matches the convention used for $H_I$ in the main text and
in \cref{app:AHT}. The sequence propagator is $U^{(N)}=U_N\cdots U_2 U_1$, and
we parametrize it as
\begin{equation}
  U^{(N)} \;=\; \exp\!\Big[-\tfrac{\i}{2}\sum_{\mu\nu}
      a_{\mu\nu}\, P_\mu^{(1)}P_\nu^{(2)}\Big],
  \qquad \mu,\nu\in\{I,x,y,z\},
  \label{eq:app-param}
\end{equation}
so that $a_{zz}$ is the accumulated conditional phase and every other
$a_{\mu\nu}$ is a parasitic term.

Two dimensionless parameters control the expansion. We normalize the coupling to
the Rabi frequency,
\begin{equation}
  J' \;=\; J/\Omega ,
  \label{eq:app-Jtilde}
\end{equation}
which is the small parameter, and we measure the free interval in units of the
pulse duration,
\begin{equation}
  r \;=\; \tau/\epsilon ,
  \qquad\text{so that}\qquad
  \phi_f \;=\; J\tau \;=\; \pi\, J'\, r .
  \label{eq:app-r}
\end{equation}
Note, that $\phi_f$ is \emph{not} independent of $J'$: at fixed
duty ratio $r$ the free phase is itself first order in $J'$, and the
expansion below is a single-parameter expansion in $J'$ at fixed $r$. The
limit $r\to0$ is a back-to-back pulse train and $r\to\infty$ recovers the
ideal delta-pulse sequence.

The $\UR{N}$ phases are taken to be
\begin{equation}
  \phi_k \;=\; \frac{(k-1)(k-2)}{2}\,\Delta\phi+\left(k-1\right)\phi_2,
  \qquad \Delta\phi \;=\; \frac{2\pi m}{N/2},
  \qquad k=1,\dots,N,
  \label{eq:app-urphases}
\end{equation}
with $m$ coprime to $N/2$, taken modulo $2\pi$; here $\Delta\phi$ is the
quadratic phase increment and $\phi_2$ is a free parameter. We fix $\phi_2$ by
requiring the phase list to be a time-symmetric palindrome,
$\phi_k=\phi_{N+1-k}$. From \cref{eq:app-urphases},
\begin{equation}
  \phi_{N+1-k}-\phi_k
  \;=\; \left(N+1-2k\right)\Big[\tfrac{1}{2}\left(N-2\right)\Delta\phi+\phi_2\Big] ,
  \label{eq:app-palin}
\end{equation}
and for it to nullify for each $k$, the expression in the square brackets must vanish modulo
$2\pi$. This determines $\phi_2$ uniquely, and independently of $m$:
\begin{equation}
  \phi_2 \;=\; -\tfrac{1}{2}\left(N-2\right)\Delta\phi
  \;\equiv\; \Delta\phi \pmod{2\pi} ,
  \qquad\text{whence}\qquad
  \bar\phi_k \;=\; \frac{k(k-1)}{2}\,\Delta\phi .
  \label{eq:app-phi2}
\end{equation}
For $\UR{6}$ and $\UR{8}$ this gives
$\bar{\phi}_6=\tfrac{\pi}{3}(0,2,0,0,2,0)$ and
$\bar{\phi}_8=\tfrac{\pi}{2}(0,1,3,2,2,3,1,0)$.

\subsection{Time-reversal selection rule}
\label{app:symmetry}

Let $W=X^{(1)}X^{(2)}$. Since $X^{\!\top}=X$,
$Y^{\!\top}=-Y$ and $U_{ZZ}$ is diagonal, transposing a single
block reverses nothing but flips the sign of every pulse phase,
$U_k(\phi_k)^{\!\top}=U_k(-\phi_k)$, while transposing a product reverses the
order of its factors. For a palindromic phase list the reversed order coincides
with the original, so
\begin{equation}
  \big(U^{(N)}\big)^{\!\top} \;=\; U^{(N)}\big|_{\phi\to-\phi}
  \;=\; W\,U^{(N)}W ,
  \label{eq:app-trs}
\end{equation}
the last step because reflecting all pulse axes about $\hat x$ is implemented by
conjugation with $W$, which leaves $H_{ZZ}$ invariant. Applying
\cref{eq:app-trs} to the generator in \cref{eq:app-param} and noting
that transposition flips the sign of terms with an odd number of $Y$
factors while conjugation by $W$ flips those with an odd number of $Y$
\emph{or} $Z$ factors, one obtains
\begin{equation}
  a_{\mu\nu}\Big[1-(-1)^{n_z(\mu\nu)}\Big]=0
  \qquad\Longrightarrow\qquad
  a_{\mu\nu}=0 \quad\text{whenever } n_z(\mu\nu) \text{ is odd},
  \label{eq:app-selection}
\end{equation}
where $n_z$ counts the number of $Z$ factors in each term in the sum (\cref{eq:app-param}). The entire parity-changing terms
$ZY$, $YZ$, $ZX$,
$XZ$ and the single-qubit terms $Z^{(q)}$ therefore vanish
\emph{identically}, to all orders in $J'$ and for every $r$, $N$ and $m$.
Breaking the palindrome by a different choice of $\phi_2$ destroys the rule and generates all of these terms at
$O(J'^3)$.

\subsection{Bare sequence}
\label{app:bare}
\paragraph{Leading order.}
At leading order in $J'$ the propagator is
\begin{equation}
  U^{(N)} \;\simeq\;
  \exp\!\Big[-\tfrac{\i}{2}\Big(
      a_{zz}\,ZZ
    + a_{xx}\,\big(XX+YY\big)\Big)\Big],
  \label{eq:app-leading}
\end{equation}
with
\begin{equation}
  a_{zz} \;=\; \frac{N}{2}\,\pi\, J'\,(1+2r)
  \;=\; N\phi_f + \frac{N}{2}\,\pi\,J' ,
  \qquad
  a_{xx}=a_{yy} \;=\; \frac{N}{4}\,\pi\, J' .
  \label{eq:app-lead-coeffs}
\end{equation}
\Cref{eq:app-lead-coeffs} demonstrates the physical content of the effective interaction: $N\phi_f$ is the
conditional phase acquired during the free intervals, and $\tfrac{N}{2}\pi J'$
is the additional contribution from the $N$ pulse intervals. Since the total
time spent pulsing is $N\epsilon$ and the coupling would accumulate
$N\pi J'$ over that time in the absence of driving, exactly \emph{half} of
the ideal in-pulse conditional phase survives.

The mechanism is transparent in the toggling frame. During a $\pi$ pulse about
$\hat{n}_k=\cos\phi_k\,\hat x+\sin\phi_k\,\hat y$ the toggled $Z^{(q)}$
precesses through a full inversion, and averaging over the pulse gives
\begin{equation}
  \overline{ZZ}\Big|_{\text{pulse }k}
  \;=\;\tfrac12\,ZZ+\tfrac12\,M_k^{(1)}M_k^{(2)} ,
  \qquad
  M_k=\sin\phi_k\,X-\cos\phi_k\,Y ,
  \label{eq:app-toggle}
\end{equation}
the coefficients being $\overline{\cos^2}=\tfrac12$ and
$\overline{\sin^2}=\tfrac12$ over $\theta\in[0,\pi]$, and $M_k$ being the
in-plane axis orthogonal to the pulse axis. For a single pulse the transverse
half therefore lands entirely on that one axis: an $\hat x$ pulse gives
$\tfrac12 ZZ+\tfrac12 YY$ and a $\hat y$ pulse gives $\tfrac12 ZZ+\tfrac12 XX$. This is the
pulse average of \cref{x-pulse,y-pulse} in \cref{app:AHT}.

The isotropic combination in \cref{eq:app-leading} is a property of the
\emph{sequence}, and it holds throughout the \ac{UR} family rather than only for the
two lengths used here. Each $\pi$ pulse inverts $Z$ and maps the transverse
plane to itself, so the axis of \cref{eq:app-toggle} enters the average
Hamiltonian carried into the toggling frame of the preceding pulses,
$M_k\to\widetilde M_k=g_{k-1}^{\dagger}M_k\,g_{k-1}$ with
$g_{k-1}=U_p(\phi_{k-1})\cdots U_p(\phi_1)$. One finds
\begin{equation}
  \sum_{k=1}^{N}\widetilde M_k^{(1)}\widetilde M_k^{(2)}
  \;=\; \frac{N}{2}\,\big(XX+YY\big) ,
  \label{eq:app-togglesum}
\end{equation}
exactly, for every $N\ge6$ and every winding $m$ coprime to $N/2$. The statement reduces to a single scalar condition. Since each $U_p$ is a $\pi$
rotation about an in-plane axis, $\widetilde M_k$ remains in the $xy$ plane and
may be written $\widetilde M_k=\cos\theta_k\,X+\sin\theta_k\,Y$, so that
\begin{equation}
  \sum_{k}\widetilde M_k^{(1)}\widetilde M_k^{(2)}
  = \frac{N}{2}\big(XX+YY\big)
  + \tfrac12\Re\Big(\textstyle\sum_k \e^{2\i\theta_k}\Big)\big(XX-YY\big)
  + \tfrac12\Im\Big(\textstyle\sum_k \e^{2\i\theta_k}\Big)\big(XY+YX\big),
  \label{eq:app-togglesum-decomp}
\end{equation}
and \cref{eq:app-togglesum} is equivalent to $\sum_k \e^{2\i\theta_k}=0$. A
$\pi$ pulse about the in-plane axis at angle $\phi$ acts on in-plane vectors as
the reflection $\alpha\mapsto2\phi-\alpha$, so
$\theta_k=2S_k+(-1)^{k-1}\big(\phi_k-\tfrac{\pi}{2}\big)$ with
$S_k=\sum_{j<k}(-1)^{j-1}\phi_j$; using $(-1)^{k-1}\phi_k=S_{k+1}-S_k$ this
collapses to
\begin{equation}
  \e^{2\i\theta_k} \;=\; -\,\e^{2\i(S_k+S_{k+1})} .
  \label{eq:app-theta}
\end{equation}
Substituting the palindromic phase list of \cref{eq:app-phi2} yields
$S_k+S_{k+1}=\tfrac12(k-1)\Delta\phi$ for $k$ odd and $-\tfrac12 k\Delta\phi$ for $k$
even, and the two parities contribute the same geometric sum:
\begin{equation}
  \sum_{k=1}^{N} \e^{2\i\theta_k}
  \;=\; -2\sum_{p=0}^{N/2-1} z^{p}
  \;=\; -2\,\frac{z^{N/2}-1}{z-1},
  \qquad z=\e^{2\i\Delta\phi}=\e^{8\pi\i m/N} .
  \label{eq:app-geom}
\end{equation}
Since $z^{N/2}=\e^{4\pi\i m}=1$ the numerator vanishes identically, so the sum
is zero for every $N$ and every $m$ unless $z=1$. With $m$ coprime to $N/2$,
$z=1$ requires $N\mid 4m$ and hence $N/2\mid 2$, i.e.\ $N=4$. This proves
\cref{eq:app-togglesum} for all $N\ge6$. Because the two parities in
\cref{eq:app-geom} vanish separately, the result is moreover independent of the
free phase $\phi_2$ and does not require the palindrome, but only the quadratic \ac{UR} phase structure.

The excluded case is not an artifact of the derivation. For $\UR{4}$ the phases
are $\bar\phi_4=\pi(0,1,1,0)$, so all four pulses are about $\pm\hat x$,
$M_k\propto Y$ throughout, and the toggling frame never rotates it away:
$\sum_k\widetilde M_k^{(1)}\widetilde M_k^{(2)}=N\,YY$. Accordingly
\cref{eq:app-leading,eq:app-lead-coeffs} apply for $N\ge6$ but not for $N=4$,
where the transverse part is maximally anisotropic, $a_{xx}=0$ and
$a_{yy}=\tfrac{N}{2}\pi J'$, with $a_{zz}$ unchanged.

Half of the in-pulse $ZZ$ interaction is thus returned to the intended operator
and the other half is distributed equally between the two transverse couplings,
so that the sum $XX+YY$ appearing in \cref{eq:app-leading} is insensitive to the
individual pulse axes. This reproduces \cref{eq:app-lead-coeffs} with no free parameters.

Two consequences follow. First, the ratio
\begin{equation}
  \frac{a_{xx}}{a_{zz}} \;=\; \frac{1}{2(1+2r)}
  \label{eq:app-ratio}
\end{equation}
is independent of $N$ and of $m$: lengthening the sequence buys no suppression
of the exchange term relative to the intended one, and only a long free interval
($r\gg1$) does. Second, the three operators in \cref{eq:app-leading}
commute, so the leading-order propagator is exactly solvable and the accumulated
phase is state dependent. The exchange operator
$XX+YY$ annihilates $\ket{00}$ and $\ket{11}$ and
has eigenvalues $\pm2$ on
$\ket{T_\pm}=(\ket{01}\pm\ket{10})/\sqrt2$, so the eigenphases of
\cref{eq:app-leading} are
\begin{equation}
  \Phi(\ket{00})=\Phi(\ket{11})=\tfrac12 a_{zz},
  \qquad
  \Phi(\ket{T_\pm}) = -\tfrac12 a_{zz} \pm a_{xx}.
  \label{eq:app-eigenphases}
\end{equation}
The measurable quantity is the phase \emph{difference} between the even- and
odd-parity subspaces, which for an ideal delta-pulse sequence would be
$N\phi_f$. Using \cref{eq:app-lead-coeffs},
\begin{equation}
  \Phi(\ket{00})-\Phi(\ket{T_\pm})
  \;=\; a_{zz}\mp a_{xx}
  \;=\; N\phi_f \;+\;
  \begin{cases}
    \tfrac14\,N\pi J', & \ket{T_+},\\[2pt]
    \tfrac34\,N\pi J', & \ket{T_-},
  \end{cases}
  \label{eq:app-statedep}
\end{equation}
so the in-pulse interaction contributes an excess conditional phase equal to
$\tfrac14$ or $\tfrac34$ of $N\pi  J'$ - a factor of three between the two
odd-parity states, and a systematic rotation error in both cases. In units of
$\pi J'$ the extra phase is $\tfrac{N}{4}$ for $\ket{T_+}$ and $\tfrac{3N}{4}$
for $\ket{T_-}$: for $\UR{6}$ these are $\tfrac32\pi J'$ and
$\tfrac92\pi J'$, and for $\UR{8}$ $2\pi J'$ and $6\pi J'$.
Equivalently, the effective in-pulse coupling seen by the two odd-parity states
differs by a factor of three.

\paragraph{Higher orders.}
Beyond leading order only the terms permitted by
\cref{eq:app-selection} appear, and all even powers of $ J'$ vanish for
the two-qubit terms. \Cref{tab:app-bare} lists the leading behaviour of every
surviving coefficient. The parity-conserving pair
$XY,YX$ is the first new structure, and its
order depends on the sequence: $O( J'^3)$ for $\UR{6}$ but $O( J'^5)$
for $\UR{8}$. The single-qubit terms $X^{(q)},Y^{(q)}$ enter at
$O( J'^4)$ for both.

\begin{table}[!tbp]
\centering
\caption{Leading contribution to each surviving coefficient of
\cref{eq:app-param} for the palindromic $\UR{N}$ orderings, in units where
$J'=J/\Omega$ and $r=\tau/\epsilon$. Coefficients with an odd number of
$Z$ factors vanish identically by \cref{eq:app-selection} and are
omitted. Entries were obtained by arbitrary-precision integration and identified
by integer-relation detection; each was checked against an independent $r$.
Terms related by qubit exchange ($a_{yx}=a_{xy}$, $a_{xI}=a_{Ix}$,
$a_{yI}=a_{Iy}$) are not listed separately.}
\label{tab:app-bare}
\begin{tabular}{llll}
\hline\hline
Term & Order & $\UR{6}$, $m=1$ & $\UR{8}$, $m=1$ \\
\hline
$a_{zz}$
  & $ J'$
  & $3\pi\,(1+2r)$
  & $4\pi\,(1+2r)$ \\
$a_{xx}=a_{yy}$
  & $J'$
  & $\dfrac{3\pi}{2}$
  & $2\pi$ \\
$a_{xy}$
  & see col.
  & $\dfrac{\sqrt3\,\pi^{3}}{64}\; J'^{3}$
  & $\dfrac{\pi^{3}}{32}\,r\; J'^{5}$ \\[4pt]
$a_{Ix}$
  & $ J'^{4}$
  & $-\dfrac{\pi^{3}}{64}\big(3+21r+40r^{2}\big)$
  & $-\dfrac{\pi^{3}}{8}\big(1+7r+12r^{2}\big)$ \\[4pt]
$a_{Iy}$
  & $J'^{4}$
  & $\dfrac{\sqrt3\,\pi^{3}}{64}\,r\big(3+8r\big)$
  & $\dfrac{\pi^{3}}{8}\,r\big(1+4r\big)$ \\
\hline\hline
\end{tabular}
\end{table}

Numerically, at $ J'=10^{-2}$ and $r=1$ the hierarchy for $\UR{8}$ is
$a_{zz}\approx0.377$, $a_{xx}=a_{yy}\approx6.28\times10^{-2}$,
$a_{Ix}\approx-7.8\times10^{-7}$, $a_{Iy}\approx1.9\times10^{-7}$ and
$a_{xy}\approx9.8\times10^{-11}$. The exchange term is thus the only parasitic
coupling of practical size.

\subsection{Removing the exchange term}
\label{app:signmatrix}

Let $S\in\{\pm1\}^{M\times2}$ be a sign matrix and conjugate the $k$-th
repetition of the sequence by
$V_k=\prod_q (Z^{(q)})^{(1-S_{kq})/2}$, so that the $M$-block propagator
is $\prod_k V_k U^{(N)} V_k$. Conjugation by $Z^{(q)}$ flips the sign of
every coefficient carrying an $X$ or $Y$ on qubit $q$ and leaves
$a_{zz}$ untouched, so $a_{zz}$ accumulates as $M$ times its single-sequence
value while a coefficient $a_{\mu\nu}$ is weighted by
$\prod_q S_{kq}^{\,n_{xy}(\mu_q)}$.

The exchange term $XX+YY$ carries one transverse
factor on \emph{each} qubit, so it is weighted by $S_{k1}S_{k2}$ and is removed
whenever the two columns of $S$ are orthogonal,
\begin{equation}
  \sum_{k=1}^{M} S_{k1}S_{k2} \;=\;0 .
  \label{eq:app-orth}
\end{equation}
The single-qubit terms carry a transverse factor on one qubit only and require
each column to be individually balanced, $\sum_k S_{kq}=0$. The minimal layer
satisfying \cref{eq:app-orth} is $M=2$ with $S=\big(\begin{smallmatrix}
+&+\\ +&-\end{smallmatrix}\big)$, which is exactly the two-block $Z$-flip layer;
adding column balance requires $M=4$, for which the rows of the $4\times4$
Hadamard matrix supply a valid choice, and $M=2^{\lceil\log_2(n+1)\rceil}$
generalizes this to $n$ qubits.

For $M=2$ the exchange term is removed \emph{exactly}, not merely order by
order and the leading behaviour becomes pure $ZZ$,
\begin{equation}
  \prod_{k=1}^{2} V_k U^{(N)} V_k
  \;\simeq\; \exp\!\Big[-\i\,\frac{N}{2}\pi J'(1+2r)\,
                        Z^{(1)}Z^{(2)}\Big],
  \label{eq:app-layer-lead}
\end{equation}
and with it the state dependence of \cref{eq:app-statedep}. Exactness is
special to $M=2$: the $M=4$ Hadamard layer of \cref{eq:app-S4} below
regenerates $a_{xx},a_{yy}$ at $O(J'^{9})$ rather than cancelling them
identically.
The reason is again a symmetry - suppose the
$M$-block propagator $U_S=\prod_k V_k U^{(N)} V_k$ satisfies
\begin{equation}
  U_S^{\top} \;=\; W\,U_S\,W ,
  \qquad W=P_{w_1}^{(1)}P_{w_2}^{(2)},
  \label{eq:app-trs2}
\end{equation}
for some pair of Pauli operators. Transposition sends
$P_\mu P_\nu\mapsto s_\top\,P_\mu P_\nu$ with
$s_\top=(-1)^{n_y}$, where $n_y$ counts the $Y$ factors, since $Y$
is the only antisymmetric Pauli matrix. Conjugation by $W$ sends
$P_\mu P_\nu\mapsto s_W\,P_\mu P_\nu$ with
\begin{equation}
  s_W \;=\; \prod_{q=1,2} \epsilon(\mu_q,w_q),
  \qquad
  \epsilon(\mu,w)=
  \begin{cases}
    +1, & \mu=I\ \text{or}\ \mu=w,\\
    -1, & \text{otherwise},
  \end{cases}
  \label{eq:app-sW}
\end{equation}
because two distinct Paulis anticommute while every Pauli commutes with itself
and with the identity. Applying \cref{eq:app-trs2} to the generator of
\cref{eq:app-param} term by term gives $a_{\mu\nu}=s_\top s_W\,a_{\mu\nu}$,
hence the selection rule
\begin{equation}
  a_{\mu\nu}\;=\;0
  \qquad\text{whenever}\qquad
  s_\top(\mu\nu)\;\neq\;s_W(\mu\nu).
  \label{eq:app-selection2}
\end{equation}
This is exact, order by order in $J'$ and also as a statement about the
resummed generator. \Cref{tab:app-rules} lists $W$ for each case, together with the plain
statement of which terms survive. The bare palindromic sequence has
$W=XX$ and recovers \cref{eq:app-selection}. The two-block
layer that flips qubit~$2$, $S=\big(\begin{smallmatrix}+&+\\
+&-\end{smallmatrix}\big)$, has $W=X^{(1)}Y^{(2)}$ and the surviving
set is $\{a_{zz},a_{xI},a_{yI},a_{zx},a_{zy}\}$. The asymmetry of that survivor set is a property of the decoupling layer. As
this $S$ has one balanced column and an unbalanced one
($\sum_k S_{k1}=2$), it acts on the two qubits differently. Note that this decoupling method
breaks the palindromic symmetry \cref{eq:app-trs} and therefore creates $a_{zx},a_{zy}$ at $O(J'^5)$,
which the bare sequence did not have. It also leaves the single-qubit terms on
the qubit whose column is unbalanced, at $O(J'^4)$. Balancing both columns requires $M=4$, for which the rows of the $4\times4$
Hadamard matrix,
\begin{equation}
  S \;=\;
  \begin{pmatrix}
    +&+\\ +&-\\ -&+\\ -&-
  \end{pmatrix},
  \label{eq:app-S4}
\end{equation}
are the natural choice; $M=2^{\lceil\log_2(n+1)\rceil}$ generalizes this to $n$
qubits, the columns being drawn from distinct nonconstant rows of a Hadamard
matrix. This layer satisfies \cref{eq:app-trs2} with
$W=Y^{(1)}Y^{(2)}$, for which \cref{eq:app-selection2} reads
simply: $a_{\mu\nu}=0$ whenever either index is the identity. The entire
single-qubit family is therefore removed exactly and symmetrically in the two
qubits.

The leading error of the $M=4$ layer is the parity-changing family
$a_{zx},a_{xz},a_{zy},a_{yz}$ at $O(J'^5)$. The two columns of \cref{eq:app-S4} are different
nonconstant Hadamard rows, so the layer treats the two qubits differently and, therefore, the coefficients are different under $1\leftrightarrow 2$. They are, however, related by
\begin{equation}
  \frac{a_{zy}}{a_{zx}}\;=\;\frac{a_{yz}}{a_{xz}}\;=\;\frac{1+3r}{r},
  \qquad
  \frac{a_{xz}}{a_{zx}}\;=\;\frac{4(1+2r)}{3+4r},
  \label{eq:app-M4ratios}
\end{equation}
For $\UR{8}$, $m=1$ and $r=1$ the four
coefficients are
$a_{zx}=-1.705\times10^{3}\,J'^{5}$,
$a_{xz}=-2.922\times10^{3}\, J'^{5}$,
$a_{zy}=-6.819\times10^{3}\, J'^{5}$ and
$a_{yz}=-1.169\times10^{4}\,J'^{5}$, so $a_{yz}$ is the largest residual.

The two layers $M=2$ and $M=4$ are thus not ordered by strength. Each forbids terms the other
allows. \Cref{eq:app-selection2} with $W=XY$ forbids all four
of $a_{xx},a_{yy},a_{xy},a_{yx}$, which $W=YY$ does not.
$W=YY$ forbids all six single-qubit terms, which
$W=XY$ does only for one qubit. \Cref{tab:app-layers}
collects the resulting orders.

\begin{table}[!tbp]
\centering
\caption{Symmetry operator $W$ of \cref{eq:app-trs2} for the bare sequence
and for each sign-matrix layer, with the surviving coefficients implied by
\cref{eq:app-selection2}. The two $M=2$ rows are
related by $1\leftrightarrow2$.}
\label{tab:app-rules}
\begin{tabular}{llll}
\hline\hline
layer & $W$ & surviving $a_{\mu\nu}$ & plain statement \\
\hline
$M=1$ (bare)
  & $XX$
  & $a_{zz}$; $a_{\mu\nu},a_{\mu I},a_{I\nu}$ with $\mu,\nu\in\{x,y\}$
  & even number of $Z$ \\
$M=2$, flip qubit $2$
  & $X^{(1)}Y^{(2)}$
  & $a_{zz},a_{xI},a_{yI},a_{zx},a_{zy}$
  & exactly one of $\mu=z$, $\nu=I$ \\
$M=2$, flip qubit $1$
  & $Y^{(1)}X^{(2)}$
  & $a_{zz},a_{Ix},a_{Iy},a_{xz},a_{yz}$
  & exactly one of $\nu=z$, $\mu=I$ \\
$M=4$, Hadamard
  & $YY$
  & all $a_{\mu\nu}$ with $\mu,\nu\neq I$
  & neither index the identity \\
\hline\hline
\end{tabular}
\end{table}

\begin{table}[!tbp]
\centering
\caption{Leading power of $J'$ in each coefficient for $\UR{8}$, $m=1$, at
$r=1$, for the bare sequence and for the two sign-matrix layers. ``$0$'' denotes
exact cancellation, verified at the $10^{-70}$ level over the full range of
$J'$ and $r$ examined rather than merely to the order shown. Coefficients
omitted from a column vanish there; for $M=1$ this is the time-reversal rule
\cref{eq:app-selection}, for $M=2$ the rule
\cref{eq:app-selection2}.}
\label{tab:app-layers}
\begin{tabular}{lccc}
\hline\hline
 & $M=1$ (bare) & $M=2$, orthogonal & $M=4$, orth.\ + balanced \\
\hline
$a_{zz}$          & $ J'$   & $ J'$   & $J'$ \\
$a_{xx},a_{yy}$   & $J'$   & $0$          & $J'^{9}$ \\
$a_{xy},a_{yx}$   & $ J'^5$ & $0$          & $ J'^{9}$ \\
$a_{xI},a_{yI}$   & $ J'^4$ & $ J'^{4}$ & $0$ \\
$a_{Ix},a_{Iy}$   & $ J'^4$ & $0$          & $0$ \\
$a_{zx},a_{zy}$   & $0$          & $ J'^5$ & $ J'^5$ \\
$a_{xz},a_{yz}$   & $0$          & $0$          & $ J'^5$ \\
\hline\hline
\end{tabular}
\end{table}
Which layer is preferable depends on the error budget rather than on the order counting alone. 

\section{Full two-qubit mGST results}
\label{app:mGST}
\begin{figure*}[!tbp]
	\centering
	\includegraphics[width=0.92\linewidth]{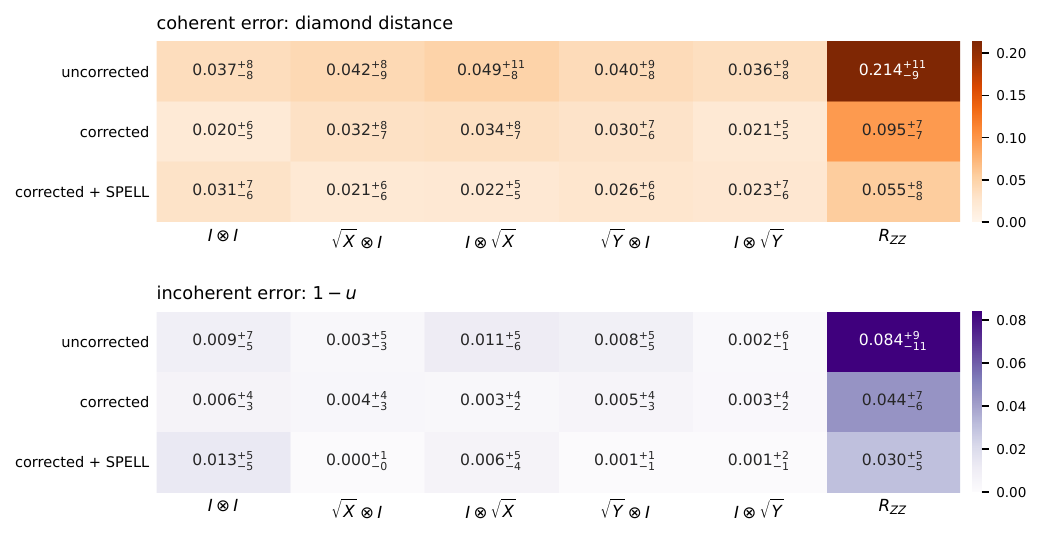}
	\caption{Gate-quality measures of the two-qubit reconstructions, for the three configurations of \cref{fig:mGST_2Q_summary} and the six gates of the set. Top: diamond distance to the target. Bottom: non-unitarity. Entries are bootstrap medians over $220$ resamples; the corresponding $95\%$ intervals are listed in the tables below.}
	\label{fig:heat_2Q}
\end{figure*}

\begin{figure*}[!tbp]
	\centering
	\framedplot[0.92\linewidth]{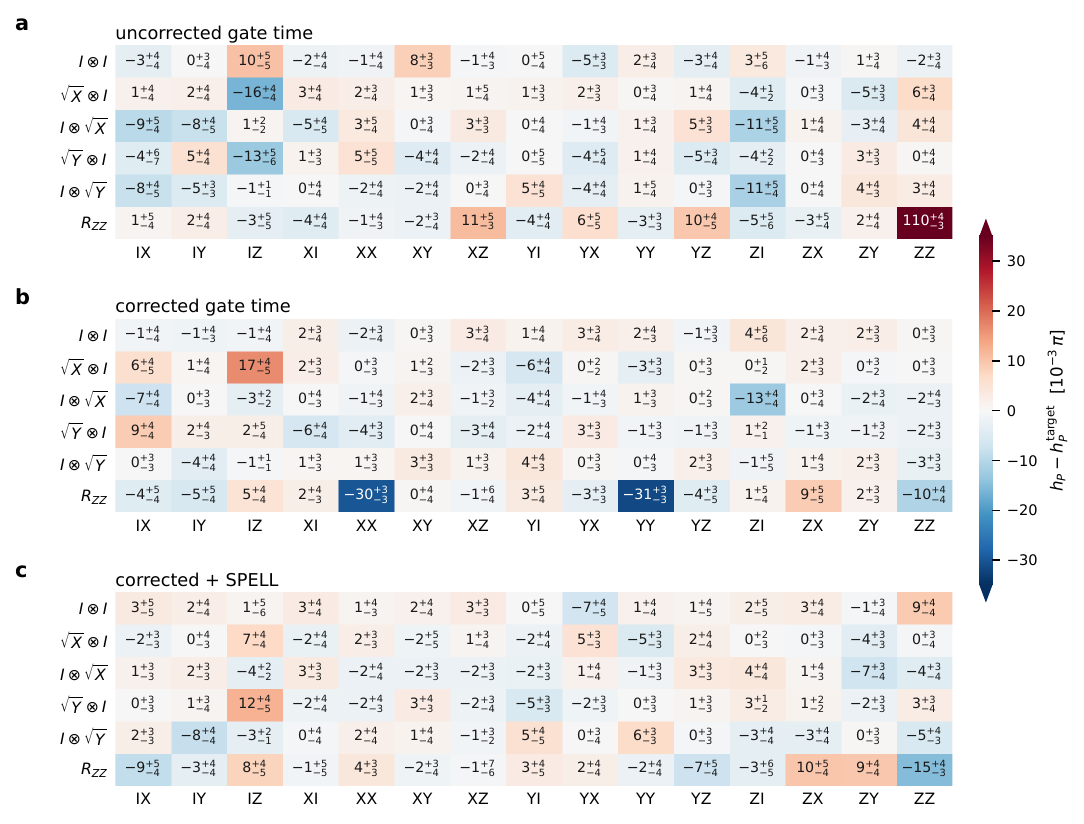}
	\caption{All fifteen non-trivial rotation-axis coefficients, relative to the target, $h_P-h_P^{\mathrm{target}}$, of every gate of the two-qubit gate set (rows) for the three configurations of \cref{fig:mGST_2Q_summary}: (a) uncorrected gate time, (b) corrected gate time, (c) corrected gate time with \ac{SPELL}, from the Kraus-rank-1 reconstructions. Each cell gives the bootstrap median in units of $10^{-3}\pi$, with the $95\%$ interval over $220$ resamples as super- and subscripts; the colour scale saturates at $\pm0.035\pi$. Apart from $h_{ZZ}$, $h_{XX}$ and $h_{YY}$ of $R_{ZZ}(-\pi/2)$, no coefficient exceeds $0.02\pi$ in magnitude.}
	\label{fig:mGST_2Q_allPauli}
\end{figure*}

\begin{figure*}
	\centering
	\framedplot[0.9\linewidth]{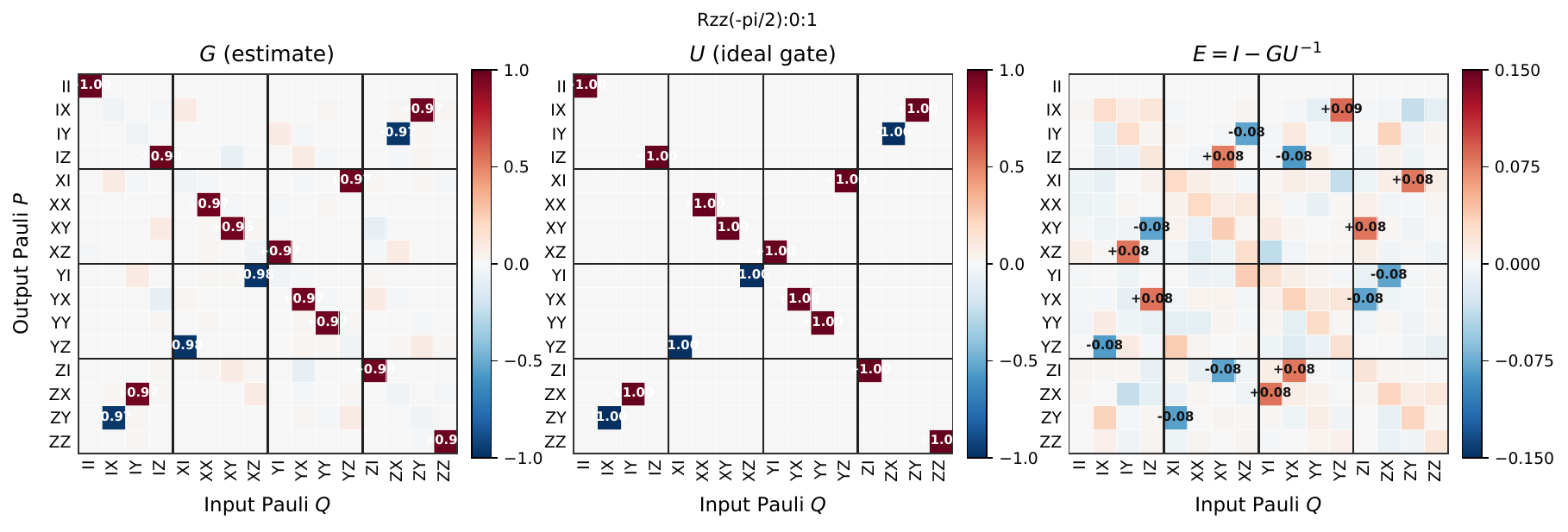}\\[2pt]
	\framedplot[0.9\linewidth]{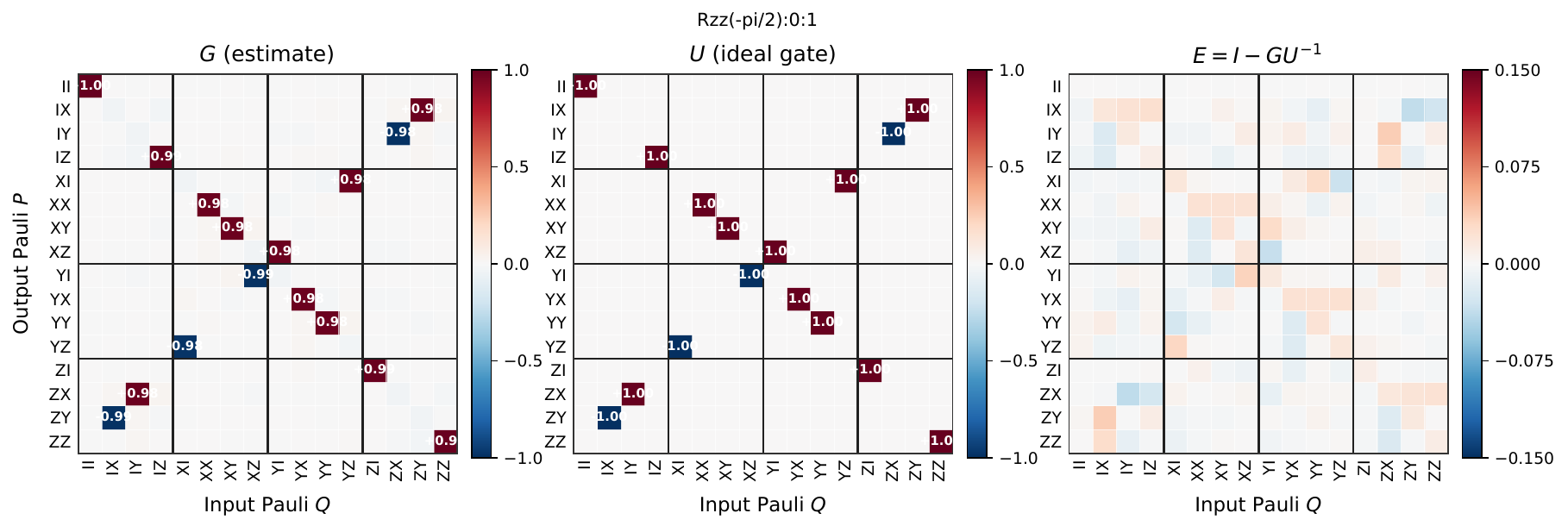}
    \caption{
      \Ac{PTM} representation of the reconstructed
      $R_{ZZ}(-\pi/2)$ gate and its error channel. Top row: gate-time correction
      without \ac{SPELL}. Bottom row: gate-time correction with \ac{SPELL}. For each
      configuration, the panels show (left) the Kraus-rank-16 mGST reconstruction,
      (right) the target unitary gate, and (center) the corresponding error channel
      $\mathcal{E} = \mathcal{I} - \hat{\mathcal{G}}\mathcal{U}^{-1}$. Without
      \ac{SPELL}, the error channel exhibits the characteristic structure associated with
      the finite-pulse-width exchange interaction discussed in Section~4. After
      applying \ac{SPELL}, these coherent error signatures are suppressed, and the
      reconstructed gate more closely matches the ideal $R_{ZZ}(-\pi/2)$ operation.
    }
	\label{fig:PTM_comparison_NoZ_vs_Z}
\end{figure*}

\FloatBarrier

\section{Robust phase estimation protocol}
\label{app:rpe_method}
This appendix summarizes the \ac{RPE} protocol~\cite{kimmel2015, rudinger2025} used in \cref{sec:validation_rpe}. Its role in this work is that of a downstream calibration routine, which relies on the evolution preserving the eigenspace of the target interaction; it is not part of the tomographic diagnosis.

\Ac{RPE} serves primarily as an efficient, high-precision calibration technique for single- and multi-qubit quantum gates~\cite{kimmel2015, rudinger2025}.\\
In particular, given a $d$-dimensional unitary $U$ with eigenstates $\ket{E_i}$ and eigenphases $\phi_i$, one wishes to measure the difference of eigenphases $\Delta_{ab} = \phi_a-\phi_b$, for example as part of a calibration routine for the quantum gate operation underlying the unitary $U$. Adopting the notation of~\cite{rudinger2025}, a standard \ac{RPE} protocol then proceeds as follows:
\begin{itemize}
	\item[-] Define
\begin{equation}
	\begin{aligned}
		\ket{x^\pm}
		&\coloneqq
		\frac{1}{\sqrt{2}}
		\bigl(\ket{E_a} \pm \ket{E_b}\bigr),
		&\qquad
		\ket{y^\pm}
		&\coloneqq
		\frac{1}{\sqrt{2}}
		\bigl(\ket{E_a} \pm i\ket{E_b}\bigr).
	\end{aligned}
\end{equation}
and
\begin{equation}
	\begin{aligned}
		N_x^\pm &= \ketbra{x^\pm}{x^\pm},
		&\qquad
		N_y^\pm &= \ketbra{y^\pm}{y^\pm},
		\\
		M_x &= N_x^+ - N_x^-,
		&
		M_y &= N_y^- - N_y^+ .
	\end{aligned}
\end{equation}
\item[-] Prepare the quantum state $\ket{x^+} = \frac{1}{\sqrt{2}}(\ket{E_a}+\ket{E_b})$
\item[-] Repeatedly apply the unitary $U$ to obtain $\ket{x^+_k} = U^k\ket{x^+} =  \frac{\e^{\i\phi_b k}}{\sqrt{2}}(\e^{\i k\Delta_{ab}}\ket{E_a}+\ket{E_b})$
\item[-] Measurement of $\langle M_x(k)\rangle = \bra{x^+_k}M_x\ket{x^+_k}$ and $\langle M_y(k)\rangle = \bra{x^+_k}M_y\ket{x^+_k}$ yields \emph{ideally}
 \begin{eqnarray}
 	\langle M_x(k)\rangle = \cos{(k\Delta_{ab})}\,,\, \langle M_y(k)\rangle = \sin{(k\Delta_{ab})}\,.
 \end{eqnarray}
\end{itemize}
From the sequence of experiments with increasing $k$ we can infer $\Delta_{ab}$ robustly. The point is now that \ac{SPAM} errors along with coherent and incoherent errors during the application of the unitary $U$ will move the initial state $\ket{x^+}$ out of the subspace $\mathcal{V} = \mathrm{Span}\{\ket{E_a},\ket{E_b}\}$. One can mitigate the effect on the observables by post-selection of the subspace events, now defining
\begin{equation}
	\begin{aligned}
		\widehat{\bigl\langle M_x(k) \bigr\rangle}
		&=
		\frac{n_x^+(k)-n_x^-(k)}
		{n_x^+(k)+n_x^-(k)},
		&\qquad
		\widehat{\bigl\langle M_y(k) \bigr\rangle}
		&=
		\frac{n_y^-(k)-n_y^+(k)}
		{n_y^+(k)+n_y^-(k)},
		&\qquad
		n^{\pm}_{x/y}(k)
		&=\widehat{\bigl\langle N^{\pm}_{x/y}(k) \bigr\rangle} \,
	\end{aligned}
	\label{eq:impr_est}
\end{equation}
where the hats indicate that these are finite-sample estimates of the expectation values. By construction 
\begin{equation}
	\Pi_{\mathcal V}
	=
	\ketbra{E_a}{E_a}
	+
	\ketbra{E_b}{E_b}
	=
	N_{x/y}^+ + N_{x/y}^-
	\label{eq:ovlp}
\end{equation}
measures the overlap with $\mathcal V$ and from \cref{eq:impr_est} we see that it determines the number of shots considered in the statistics.


\end{document}